\documentclass[12pt]{article}

\usepackage[margin=1in]{geometry}
\usepackage[utf8]{inputenc}
\usepackage{amsmath,amssymb}
\usepackage{amsthm,mathtools}
\usepackage{enumitem}
\usepackage{natbib}
\usepackage{chapterbib}
\usepackage{setspace}
\usepackage{xcolor}
\usepackage[hidelinks,colorlinks=true,linkcolor=magenta,citecolor=blue,urlcolor=blue,hypertexnames=false]{hyperref}
\usepackage{mathpazo}
\allowdisplaybreaks

\newtheorem{theorem}{Theorem}
\newtheorem{corollary}[theorem]{Corollary}
\newtheorem{lemma}{Lemma}[section]
\newtheorem{proposition}{Proposition}[section]
\newtheorem{appcorollary}{Corollary}[section]
\theoremstyle{definition}
\newtheorem{assumption}{Assumption}
\newcommand{\E}{\mathbb E}
\newcommand{\Prb}{\mathbb P}
\newcommand{\R}{\mathbb R}
\newcommand{\Z}{\mathbb Z}
\newcommand{\cH}{\mathcal H}
\newcommand{\cA}{\mathcal A}
\newcommand{\cC}{\mathcal C}
\newcommand{\cF}{\mathcal F}
\newcommand{\cL}{\mathcal L}
\newcommand{\norm}[1]{\lVert #1\rVert}

\newcommand{\pto}{\xrightarrow{P}}
\newcommand{\op}{o_P}
\newcommand{\Op}{O_P}
\newcommand{\Cov}{\operatorname{Cov}}
\newcommand{\Var}{\operatorname{Var}}
\newcommand{\dBL}{d_{\mathrm{BL}}}
\newcommand{\dTV}{d_{\mathrm{TV}}}
\newcommand{\G}{\mathbb G}

\newcommand{\thhat}{\widehat\theta}
\newcommand{\psihat}{\widehat\psi}
\newcommand{\mhat}{\widehat m}
\newcommand{\Ghat}{\widehat\Gamma}

\newcommand{\PaperTitle}{Uniform Inference on Impulse Response Surfaces}
\newcommand{\PaperAuthor}{Giorgi Nikolaishvili}

\title{\textbf{\PaperTitle}\footnote{
    I thank Andrii Babii, Eric Ghysels, Julian Ludwig, and Mike Owyang for helpful discussions and participants at CFE-CMStatistics 2026 for their valuable feedback.
    Computations were performed using the Wake Forest University High Performance Computing Facility.
    All errors are my own.
    }
    }
\author{
    \PaperAuthor \\ Wake Forest University \\
    \href{mailto:nikolag@wfu.edu}{nikolag@wfu.edu}
}
\date{
    This Version: \today \\
    \href{https://giorginikolaishvili.com/research.html}{\color{magenta}[Access the Most Recent Version]}
    }

\begin{document}
\maketitle

\begin{abstract}
\noindent 
In nonlinear dynamic models, impulse responses may vary with the size and sign of the shock.
The collection of these responses across shock sizes and horizons forms an impulse response surface.
Testing the shape restrictions that parametric models impose on this surface requires flexible estimation and joint inference across shock sizes and horizons.
I develop uniform inference methods for impulse response surfaces estimated using semiparametric local projections.
I establish a functional Gaussian limit over a continuum of shock sizes and a finite set of horizons and show that a dependent multiplier bootstrap consistently approximates it.
These results yield simultaneous confidence bands and joint tests that allow us to assess whether and where parametric restrictions on the surface fail.
In an illustration, I find that nonlinearities in the dynamic relationship between daily S\&P 500 returns and implied volatility extend beyond the piecewise-linear asymmetry from the volatility literature.

\vspace{1em}

\end{abstract}

\clearpage
\doublespacing

\section{Introduction}\label{sec:intro}

In nonlinear dynamic systems, impulse responses may depend on the size and sign of the shock.
The collection of these responses over a range of shock sizes and horizons forms an impulse response surface.
Conventional linear VAR and local projection estimators impose proportionality in shock size and sign symmetry on this surface by construction.
Nonlinear specifications that relax these restrictions typically impose others through the choice of functional form.
Evidence against linearity thus leaves open the question of how well a given nonlinear specification describes the propagation of shocks of different sizes and signs over time.

This paper develops methods for testing restrictions on the shape of the impulse response surface jointly over a continuum of shock sizes and a fixed set of horizons.
Semiparametric local projections \citep{goncalves2026} are particularly well suited to this purpose as they allow us to estimate average responses to shifts of different sizes and signs without imposing a parametric functional form on the impulse response surface.
While the pointwise theory allows for inference at any prespecified shock size and horizon, the shock sizes and horizons at which the estimated responses depart most from a given specification are themselves determined by the data.
Since the responses are estimated from the same serially dependent sample, assessing the statistical significance of these departures requires accounting jointly for sampling uncertainty across shock sizes and horizons.

I establish a functional Gaussian limit for the normalized estimation error of the impulse response surface and show that a dependent multiplier bootstrap consistently approximates this limit without refitting the first stages.
Establishing uniform asymptotic linearity requires controlling both the magnitude of the first-stage errors and their variation with shock size under serial dependence.
I derive bounds that accommodate unbounded density ratios and conditional residual moments, thereby allowing for conditionally Gaussian shocked variables and more general forms of conditional heteroskedasticity. 
I further show that serial dependence in the multiplier weights introduces no additional rate requirements on the first-stage estimators.
I use these results to construct simultaneous confidence bands for the surface and for deviations from restrictions on its shape.
The latter yield joint tests of the restrictions and identify the shock sizes and horizons at which departures from them are statistically significant.

I examine the finite-sample performance of these procedures in a Monte Carlo study.
Coverage of the simultaneous confidence bands is close to the nominal level in the linear benchmark and modestly lower, on average, under strong nonlinearity.
The joint tests of proportionality and sign symmetry reject at close to the nominal rate under the null.
Power generally increases with the sample size and the degree of nonlinearity.

In the empirical application, I use daily data on the S\&P~500 and the VIX from 1990 to 2026 to study the dynamic relationship between equity returns and implied volatility \citep[see also][]{chen2011}.
Consistent with the findings of \citet{hibbert2008} and \citet{whaley2009}, I find that negative return shifts are associated with larger increases in implied volatility than the decreases associated with positive shifts of the same magnitude.
This asymmetry persists over subsequent trading days.
Motivated by the news term in the EGARCH model of \citet{nelson1991}, I allow the conditional mean of the change in log VIX to have separate, constant slopes for positive and negative returns.
This additive kink captures much of the nonlinearity in the estimated surface.
The joint tests nevertheless reject the restriction implied by the kink, as well as linearity and sign symmetry.
Beyond the first two trading days, the simultaneous band reveals significant departures from the kink only for large negative shifts.
Pointwise inference suggests a considerably more widespread pattern of misspecification.
These findings illustrate how simultaneous inference can guide the specification of nonlinear dynamic models by identifying where greater flexibility is warranted.

\paragraph{Related Literature.}
\label{sec:related-literature}
I build on the doubly robust semiparametric local projection estimator of \citet{goncalves2026}, retaining its neighbors-left-out cross-fitting scheme \citep{semenova2023}.
Relative to the pointwise theory of \citet{goncalves2026}, establishing uniform asymptotic linearity requires additional control over how the first-stage errors vary with shock size.
At the same time, I relax their boundedness restrictions by controlling the size of these errors in weighted norms.
This allows for conditionally Gaussian shocked variables, for which the density ratio is unbounded for every nonzero shift.
Allowing for unbounded conditional residual moments accommodates more general forms of conditional heteroskedasticity.
I verify the first-stage conditions for a series estimator under primitive smoothness and tail restrictions.

Much of the literature on simultaneous inference for impulse responses, including \citet{jorda2009}, \citet{inoue2016}, and \citet{montielolea2019}, has focused on linear models.
In these models, the response to a unit shock at each horizon determines the response to a shock of any other size.
More recently, \citet{david2026} develop uniform inference for state-dependent local projections in micro-macro panels.
At each horizon, the conditional mean of the outcome is affine in the shock, with a slope that varies nonparametrically with a predetermined state.
Their confidence bands are uniform over the state at a given horizon, and proportionality and sign symmetry hold by assumption.
In this paper, the continuous index is the shock itself and uniformity extends jointly across horizons, so that proportionality and sign symmetry become testable restrictions.

\citet{kolesar2025} show that linear local projections on observed exogenous shocks can identify positively weighted averages of marginal effects in nonlinear models.
The proportionality test developed here assesses whether a single slope at each horizon suffices to describe the average responses to shifts of different sizes and signs.
\citet{kilian2011} test sign symmetry of structural impulse responses jointly across horizons at a fixed shock magnitude.
\citet{caravello2024} show how even and odd shock transformations in local projections distinguish sign and size nonlinearities under a symmetric shock distribution.
I test sign symmetry of the average-shift responses jointly over a continuum of shock magnitudes and multiple horizons, without requiring symmetry of the shock distribution.

Multiplier bootstrap bands over a continuous index are available for orthogonal-score estimators \citep{belloni2018} and incremental-intervention effects \citep{kennedy2019}.
Both approaches rely on independent observations and independent multipliers.
In the present setting, independent multipliers would omit the lagged covariances of the local projection scores.
I build on the functional central limit theorem of \citet{doukhan1995} and adapt the dependent multiplier arguments of \citet{doukhan2015} and \citet{bucher2016} to estimated, potentially unbounded scores indexed by shock size and horizon.
I show that serial correlation in the multiplier weights leaves the first-stage error bounds unchanged, so the first-stage conditions for uniform asymptotic linearity also suffice for the bootstrap.

\paragraph{Outline.}
I describe the estimation framework in Section~\ref{sec:setup} and develop the asymptotic theory in Section~\ref{sec:asymptotic}.
Section~\ref{sec:inference} explains how to construct simultaneous confidence bands and test hypotheses about the shape of the impulse response surface.
I study the coverage of the bands and the size and power of the tests on finite samples in Section~\ref{sec:simulations} and apply these methods to the dynamic news impact curve in Section~\ref{sec:application}.
Section~\ref{sec:conclusion} concludes.

\section{Framework}\label{sec:setup}

The impulse response surface collects the average-shift responses targeted by semiparametric local projections and is estimated using a doubly robust estimator \citep{goncalves2026}.
To accommodate a wider class of shocked variables (including conditionally Gaussian ones) and more general forms of conditional heteroskedasticity, I allow density ratios and conditional residual moments to be unbounded.

\subsection{Data}\label{sec:data}

Assume a fixed probability law $P$.
The primitive process $(S_t)_{t\in\Z}$ takes values in a standard Borel space and is strictly stationary and geometrically $\beta$-mixing (absolutely regular).
Its $\beta$-mixing coefficients satisfy
\begin{equation}\label{eq:mix}
\beta_S(j)\le C_\beta e^{-c_\beta j},\qquad j\ge1,
\end{equation}
for some constants $C_\beta,c_\beta>0$.

Let $t$ index the anchor dates, with $X_t$ denoting the variable to be shifted and $Z_t$ the conditioning variables.
Let $U_t=(X_t,Z_t)$.
Also let $Y_{t+h}$ denote the outcome at horizon $h$.
Suppose the horizons of interest are $\cH=\{0,\ldots,H\}$ for a fixed integer $H\ge0$.

A common observation window collects all variables used at anchor $t$, including lagged conditioning variables and outcomes at positive horizons:
\[
W_t=W(S_{t-p},\ldots,S_{t+H}),
\]
where $p\ge0$ is a fixed integer bounding the number of past periods required and $W$ is a measurable map.
The window contains both $U_t$ and the outcome vector $(Y_{t+h})_{h\in\cH}$.
The projections differ across horizons only in the outcome selected from the common window.
Since $p$ and $H$ are fixed, $(W_t)$ inherits stationarity and geometric $\beta$-mixing from $(S_t)$ despite the overlap between neighboring windows.
In fact, $\beta_W(j)\le\beta_S(j-p-H)$ for $j>p+H$.

The estimation sample consists of the $T$ anchors for which the entire observation window is available, indexed by $t=1,\ldots,T$. 
Using this common sample across horizons facilitates joint inference on the horizon-specific estimates.
With a slight abuse of notation, $P$ also denotes the common law of $W_t$: for a measurable function $f$ of the window, $Pf=\E[f(W_t)]$ and $\norm{f}_q=(P|f|^q)^{1/q}$.

\subsection{Target}\label{sec:surface}

For each horizon $h\in\cH$, define the conditional mean function
\[
g_{0,h}(x,z)=\E[Y_{t+h}\mid U_t=(x,z)].
\]
By stationarity, $g_{0,h}$ does not depend on $t$.
For a generic window $W$, the time index is suppressed.
Thus $U=(X,Z)$ and $Y_h$ is the horizon-$h$ outcome.

The target at horizon $h$ and shock size $\delta$ is the average change in the conditional mean when $X$ is shifted by $\delta$ and $Z$ is held fixed,
\[
\theta_h(\delta)=P\{g_{0,h}(X+\delta,Z)-g_{0,h}(U)\}.
\]
Let shock sizes range over a fixed compact interval $\Delta=[\delta_-,\delta_+]$ of length $D>0$, and define the index set $\cA=\cH\times\Delta$. 
The collection $\theta=(\theta_h(\delta))_{(h,\delta)\in\cA}$ is the \textit{impulse response surface}.

\subsection{DR score}\label{sec:score}

Estimation error in a flexible fit of $g_{0,h}$ may vanish more slowly than $T^{-1/2}$ and generally enters the plug-in estimator at first order.
The doubly robust (DR) score of \citet{goncalves2026} eliminates this first-order sensitivity.

For every $\delta\in\Delta$, assume that the law of $(X_t+\delta,Z_t)$ is absolutely continuous with respect to the law of $U_t$.
This overlap condition holds, for example, if the conditional density of $X$ given $Z$ is positive everywhere on the real line.
Denote the Radon--Nikodym derivative by $r_\delta(u)$, and take it to be jointly measurable in $(\delta,u)$.
Then
\begin{equation}\label{eq:shift}
 P\{v(X+\delta,Z)\}=P\{r_\delta(U)v(U)\}
\end{equation}
for every function $v$ for which both sides are integrable. 
When conditional densities exist,
\[
 r_\delta(x,z)=\frac{f_{X\mid Z}(x-\delta\mid z)}{f_{X\mid Z}(x\mid z)}.
\]

Applying \eqref{eq:shift} with $v=g_{0,h}$ gives a second expression for the target,
\[
 \theta_h(\delta)=P\{\alpha_{0,\delta}(U)g_{0,h}(U)\},
 \qquad \alpha_{0,\delta}=r_\delta-1.
\]

The DR score combines the two representations of the target.\footnote{%
    The centered score in \eqref{eq:psi} is the stochastic-shift influence function of \citet{diaz2012} minus the influence function for the unshifted mean.
    When $\alpha_{0,\delta}\in L^2(P_U)$, it is the Riesz representer of $g\mapsto P\{g(X+\delta,Z)-g(U)\}$, and the DR score takes the form derived by \citet{chernozhukov2022adml} for linear functionals of a regression.
    The analysis also covers density-ratio adjustments outside $L^2(P_U)$.
    }
For generic nuisance functions $g=(g_h)_{h\in\cH}$ and $\alpha=(\alpha_\delta)_{\delta\in\Delta}$, define
\begin{equation}\label{eq:score}
 m_{h,\delta}(W;g,\alpha)
 =g_h(X+\delta,Z)-g_h(U)+\alpha_\delta(U)\{Y_h-g_h(U)\}.
\end{equation}
The last term adds the residual weighted by $\alpha_\delta(U)$ to the plug-in response.
Assume throughout that every term of \eqref{eq:score} is integrable at the true nuisance functions $(g_0,\alpha_0)$.
Let $e_h=Y_h-g_{0,h}(U)$. 
By iterated expectations,
\begin{equation}\label{eq:target}
 \theta_h(\delta)=P\,m_{h,\delta}(W;g_0,\alpha_0).
\end{equation}
Define the centered score
\begin{equation}\label{eq:psi}
 \psi_{h,\delta}(W)=m_{h,\delta}(W;g_0,\alpha_0)-\theta_h(\delta)
 \, .
\end{equation}

Away from the truth, whenever $(g,\alpha)$ is such that all terms are integrable, combining \eqref{eq:shift} with the conditional mean-zero property of $e_h$ yields
\[
 P\,m_{h,\delta}(W;g,\alpha)-\theta_h(\delta)
 =-P\big[\{\alpha_\delta(U)-\alpha_{0,\delta}(U)\}\{g_h(U)-g_{0,h}(U)\}\big].
\]
Only the product of the two first-stage errors enters the bias, so the bias vanishes when either nuisance function is correct and is second order otherwise.

\subsection{Estimation}\label{sec:nlo}

Following the double machine learning framework of \citet{chernozhukov2018}, I combine the DR score with cross-fitting.
To account for serial dependence, I use neighbors-left-out (NLO) cross-fitting \citep{semenova2023}.

Fix an integer $K\ge4$ and let $T$ run through multiples of $K$.
Divide the $T$ anchors into $K$ consecutive blocks of size $m=T/K$.
For each fold $k$, define the evaluation block $I_k$ and the training set $J_k$ by
\begin{equation}\label{eq:folds}
 I_k=\{(k-1)m+1,\ldots,km\},\qquad
 J_k=\bigcup_{\substack{1\le j\le K\\|j-k|>1}} I_j.
\end{equation}
Excluding the adjacent blocks leaves a gap between the training and evaluation samples that grows with $T$.
Under \eqref{eq:mix}, the two samples are therefore asymptotically independent (Lemma~\ref{lem:transfer}).

The training input $V_k$ consists of the windows $(W_t:t\in J_k)$ and any algorithmic randomness independent of the time series.
The fits $\widehat g_k=(\widehat g_{k,h})_{h\in\cH}$ and $\widehat\alpha_k=(\widehat\alpha_{k,\delta})_{\delta\in\Delta}$ use only $V_k$, as do all tuning and preprocessing choices.
The regression fit is common across shock sizes, and the density-ratio adjustment fit is common across horizons.
Both fits must have jointly measurable evaluations that are finite at every argument used, including shifted points $(X+\delta,Z)$ outside the observed range of the training data.
Overlapping training samples may induce dependence between fits across folds.

I evaluate each anchor's score with the fits from its own fold and average over all anchors to obtain
\begin{equation}\label{eq:est}
 \thhat_h(\delta)=\frac1T\sum_{k=1}^K\sum_{t\in I_k}
 m_{h,\delta}(W_t;\widehat g_k,\widehat\alpha_k).
\end{equation}

\section{Asymptotic Theory}\label{sec:asymptotic}

This section establishes uniform asymptotic linearity under conditions on the first-stage fits and a functional Gaussian limit under separate conditions on the true scores. 
It then establishes the validity of the dependent multiplier bootstrap based on the fitted scores.

\subsection{Uniform asymptotic linearity}\label{sec:ual}

The conditions for uniform asymptotic linearity depart from those in the pointwise theory of \citet{goncalves2026} in two respects.
Weighted norms control first-stage errors while accommodating unbounded density ratios and conditional residual moments.
Uniformity additionally requires control of the variation of these errors in shock size.

Under NLO cross-fitting, the fits of each fold can be treated as fixed when its evaluation block is averaged (Lemma~\ref{lem:transfer}).
Accordingly, fix a training input, suppress the fold index, and write the regression and adjustment errors as
\[
 d_h=\widehat g_h-g_{0,h},\qquad b_\delta=\widehat\alpha_\delta-\alpha_{0,\delta}.
\]
Substituting into \eqref{eq:score} gives the exact decomposition
\begin{align}
 m_{h,\delta}(W;\widehat g,\widehat\alpha)-m_{h,\delta}(W;g_0,\alpha_0)
 &=A_{h,\delta}+B_{h,\delta}-C_{h,\delta},\label{eq:decomp}\\
 A_{h,\delta}&=d_h(X+\delta,Z)-r_\delta(U)d_h(U),\notag\\
 B_{h,\delta}&=b_\delta(U)e_h,\qquad
 C_{h,\delta}=b_\delta(U)d_h(U),\notag
\end{align}
which is the algebra of \citet[Appendix~B]{goncalves2026}, now indexed by $(h,\delta)$.
By \eqref{eq:shift} and the conditional mean-zero property of $e_h$,
\begin{equation}\label{eq:means}
 PA_{h,\delta}=PB_{h,\delta}=0,\qquad
 P\{m_{h,\delta}(W;\widehat g,\widehat\alpha)-m_{h,\delta}(W;g_0,\alpha_0)\}=-PC_{h,\delta}.
\end{equation}
Assumption~\ref{as:nuis} controls the centered empirical processes of $A$ and $B$ uniformly in $\delta$, while Assumption~\ref{as:product} controls $C$, including the $\sqrt T$-scaled product bias.

\begin{assumption}[Admissible fits]\label{as:versions}
There is a fixed set of windows of $P$-probability one on which, for every training input, the paths
\[
 \delta\mapsto d_h(X+\delta,Z),\quad
 \delta\mapsto r_\delta(U),\quad
 \delta\mapsto b_\delta(U)
\]
are finite and continuous.\footnote{%
    The condition requires continuity of the evaluation maps themselves on a common set of full probability. 
    Together with joint measurability, this ensures measurability of the suprema below.
    }
For each fold and every sufficiently large $T$, there is a deterministic measurable set $\mathcal V_{k,T}$ of training inputs such that
\[
 \max_{k\le K}\Prb(V_k\notin\mathcal V_{k,T})\le\pi_T\longrightarrow0.
\]
For every input in $\mathcal V_{k,T}$, each term in \eqref{eq:decomp} is integrable, and the bounds in Assumptions~\ref{as:nuis} and~\ref{as:product} hold with deterministic sequences common to all folds and horizons.
\end{assumption}

\begin{assumption}[Size and shift regularity of score errors]\label{as:nuis}
For some fixed $2\le s<q<\infty$ and $1/s<\kappa\le1$, write $F_A=A$ and $F_B=B$.
For $j\in\{A,B\}$, there are deterministic $r_{j,T}>0$ and $L_{j,T}\ge0$ such that
\begin{align}
 \sup_{h,\delta}\norm{F_{j,h,\delta}}_q&\le r_{j,T},\label{eq:radii}\\
 \max_h\norm{F_{j,h,\delta}-F_{j,h,\delta'}}_q
 &\le L_{j,T}|\delta-\delta'|^\kappa,\qquad\delta,\delta'\in\Delta,\label{eq:moduli}\\
 r_{j,T}&\longrightarrow0,\qquad
 L_{j,T}r_{j,T}^{s\kappa-1}\longrightarrow0.\label{eq:rates}
\end{align}
\end{assumption}

\begin{assumption}[Bilinear remainder]\label{as:product}
One of the following alternatives holds on the same admissible-input sets.
\begin{enumerate}[label=(\alph*)]
\item \emph{Centered-product condition.}
Equations~\eqref{eq:radii}--\eqref{eq:rates} also hold for $F_C=C$, and
\begin{equation}\label{eq:bias}
 \sup_{h,\delta}|P\{b_\delta(U)d_h(U)\}|\le b_T,
 \qquad \sqrt T\,b_T\longrightarrow0.
\end{equation}
\item \emph{Product-envelope condition.}
Instead of the preceding restrictions on $C$,
\begin{equation}\label{eq:env}
 P\!\left[\sup_{\delta\in\Delta}|b_\delta(U)|\max_{h\in\cH}|d_h(U)|\right]
 \le e_T,\qquad \sqrt T\,e_T\longrightarrow0.
\end{equation}
\end{enumerate}
\end{assumption}

\begin{theorem}[Uniform asymptotic linearity]\label{th:ual}
Under the framework of Section~\ref{sec:setup} and Assumptions~\ref{as:versions}--\ref{as:product},
\begin{equation}\label{eq:ual}
 \max_{h\in\cH}\sup_{\delta\in\Delta}
 \left|\sqrt T\{\thhat_h(\delta)-\theta_h(\delta)\}
       -\frac1{\sqrt T}\sum_{t=1}^T\psi_{h,\delta}(W_t)\right|=\op(1).
\end{equation}
\end{theorem}

The proof of Theorem~\ref{th:ual} (Appendix~\ref{app:ual}) bounds the centered empirical processes uniformly over $\Delta$ for each fixed admissible input.
Lemma~\ref{lem:transfer} transfers these bounds to the fitted inputs.

For the centered terms, a vanishing radius $r_{j,T}$ suffices pointwise.
Uniformity also requires control of the modulus $L_{j,T}$ relative to the radius.
In the Lipschitz case ($\kappa=1$, $s=2$), \eqref{eq:rates} allows $L_{j,T}$ to diverge provided $r_{j,T}L_{j,T}\to0$.
The restriction on the modulus weakens as $s$ approaches $q$.
Appendix~\ref{app:primitive} gives derivative-based sufficient conditions for \eqref{eq:moduli}.

Unbounded density ratios and conditional residual moments affect the analysis through the radii.
Let $w_{h,q}(u)=\{\E[|e_h|^q\mid U=u]\}^{1/q}$.
For every admissible input, \eqref{eq:shift} and conditional integration give
\begin{align}
 \norm{A_{h,\delta}}_q
 &\le\norm{r_\delta^{1/q}d_h}_q+\norm{r_\delta d_h}_q,\label{eq:weightedA}\\
 \norm{B_{h,\delta}}_q&=\norm{w_{h,q}b_\delta}_q.\label{eq:weightedB}
\end{align}
Equation~\eqref{eq:weightedA} gives more weight to regression errors where the shift moves probability mass, and \eqref{eq:weightedB} to adjustment errors where the outcome is more volatile.
If $r_\delta$ and $w_{h,q}$ are bounded, as in \citet[Assumption~2(i)--(ii)]{goncalves2026}, ordinary $L^q$ consistency suffices for the radii to vanish.
If $X\mid Z\sim N(\mu(Z),\sigma^2)$, then
\[
 r_\delta(x,z)=\exp\left\{\frac{\delta\{x-\mu(z)\}}{\sigma^2}-\frac{\delta^2}{2\sigma^2}\right\},
\]
which is unbounded for every $\delta\ne0$ but has finite moments of all orders, uniformly over $\Delta$.
By H\"older's inequality, $L^{qa}$ consistency of $\widehat g_h$ for some $a>1$ suffices for the radius in \eqref{eq:weightedA} to vanish.

By the Cauchy--Schwarz inequality, \eqref{eq:bias} holds if $\sqrt T\,(\sup_\delta\norm{b_\delta}_2)(\max_h\norm{d_h}_2)\to0$, and \eqref{eq:env} holds if
\[
 \sqrt T\,\Big\|\sup_{\delta\in\Delta}|b_\delta|\Big\|_2\,\Big\|\max_{h\in\cH}|d_h|\Big\|_2\longrightarrow0.
\]
Alternative~(a) avoids the envelope over $\Delta$ but requires $C$ to satisfy Assumption~\ref{as:nuis}, with sufficient radius $\sup_{h,\delta}\norm{b_\delta d_h}_q$.
Neither alternative implies the other.

Appendix~\ref{app:series} gives primitive conditions under which a common tensor series for the conditional mean and the Riesz adjustment satisfies Assumptions~\ref{as:versions}, \ref{as:nuis} and~\ref{as:product}(a).
The construction allows both functions to require approximation and accommodates unbounded density ratios and conditional residual moments.
It also illustrates how the product-rate condition in \eqref{eq:bias} can hold even when the rate established for one of the two first stages is slower than $T^{-1/4}$.

\subsection{Functional Gaussian limit}\label{sec:fclt}

A functional Gaussian limit for the normalized sum of the true scores requires conditions at the truth only.
Assumption~\ref{as:oracle} is the oracle counterpart of Assumption~\ref{as:nuis}, with fixed rather than vanishing bounds and possibly different exponents.

\begin{assumption}[Oracle regularity]\label{as:oracle}
For some fixed $2\le s_0<q_0<\infty$ and $1/s_0<\kappa_0\le1$, the true scores have jointly measurable evaluations and continuous shift paths on a common set of $P$-probability one.
Moreover, for finite constants $M_0$ and $L_0$,
\begin{equation}\label{eq:oracle}
 \sup_{h,\delta}\norm{\psi_{h,\delta}}_{q_0}\le M_0,
 \qquad
 \max_h\norm{\psi_{h,\delta}-\psi_{h,\delta'}}_{q_0}
 \le L_0|\delta-\delta'|^{\kappa_0}.
\end{equation}
\end{assumption}

With a scalar shock index and finitely many horizons, the smoothness condition ensures polynomial bracketing numbers.
The scores may be unbounded and their variances may vanish.
Theorem~\ref{th:fclt} uses only $q_0>2$ and $q_0\kappa_0>1$ --- the exponent $s_0$ enters only later in the bootstrap results of Section~\ref{sec:bootstrap}.
Appendix~\ref{app:primitive} gives derivative-based sufficient conditions.

Write $\cC=C(\Delta)^{H+1}$ for the space of surfaces continuous in shock size, with norm $\norm{z}_\infty=\max_h\sup_\delta|z_h(\delta)|$, and abbreviate $a=(h,\delta)$ and $\psi_a=\psi_{h,\delta}$.
Define the long-run covariance kernel
\begin{equation}\label{eq:Gamma}
 \Gamma(a,b)=\sum_{j\in\Z}\Cov\{\psi_a(W_0),\psi_b(W_j)\}.
\end{equation}
Its diagonal $\Gamma(a,a)$ is the long-run variance of the pointwise estimator, which a HAC estimator targets in a standard local projection.
Simultaneous inference also depends on the off-diagonal entries of $\Gamma$ that capture dependence across shock sizes and horizons.

\begin{theorem}[Functional Gaussian limit]\label{th:fclt}
Under the framework of Section~\ref{sec:setup} and Assumption~\ref{as:oracle}, the series in \eqref{eq:Gamma} converges absolutely, uniformly in $(a,b)$, and there is a centered Gaussian random element $Z\in\cC$ with covariance $\Gamma$ such that
\begin{equation}\label{eq:oracleclt}
 Z_T=\left(\frac1{\sqrt T}\sum_{t=1}^T\psi_{h,\delta}(W_t)\right)_{h,\delta}
 \ \Rightarrow\ Z\quad\text{in }\cC.
\end{equation}
If the assumptions of Theorem~\ref{th:ual} also hold, then
\begin{equation}\label{eq:feasibleclt}
 \sqrt T(\thhat-\theta)\Rightarrow Z\quad\text{in }\cC.
\end{equation}
\end{theorem}

The oracle limit follows from the functional central limit theorem for absolutely regular processes of \citet{doukhan1995}, whose bracketing condition is verified by Assumption~\ref{as:oracle}.
Theorem~\ref{th:ual} then transfers the limit to the estimated surface (Appendix~\ref{app:dmr}).

The limit permits degenerate coordinates.
If $0\in\Delta$, then $r_0=1$, $\alpha_{0,0}=0$, and $\psi_{h,0}=0$, so $Z_h(0)=0$ for every $h$.
Although this poses no issues for the unstudentized surface, a neighborhood of $\delta=0$ has to be treated with care for studentized bands (as discussed in the next Section).

\subsection{Dependent multiplier bootstrap}\label{sec:bootstrap}

The dependent multiplier bootstrap approximates the law of $Z$ by multiplying the fitted scores from a single round of NLO estimation by serially correlated Gaussian weights, without refitting the first stage.

Let $k(t)$ be the fold containing anchor $t$, and recall $a=(h,\delta)$.
Fit the nuisances once and store the fitted scores, centered at the full-sample estimate \eqref{eq:est},
\begin{equation}\label{eq:fittedscores}
 \psihat_{t,a}=\mhat_{t,a}-\thhat_a,
 \qquad \mhat_{t,a}=m_a(W_t;\widehat g_{k(t)},\widehat\alpha_{k(t)}).
\end{equation}
Choose a deterministic integer bandwidth satisfying
\begin{equation}\label{eq:bandwidth}
 \ell_T\to\infty,\qquad \ell_T^3/T\to0,
\end{equation}
for example $\ell_T=\lfloor T^{1/4}\rfloor$.
I use the moving-average construction of \citet{buhlmann1993}, described by \citet{bucher2016}.
Following \citet{doukhan2015}, I give each Gaussian innovation equal weight.
Draw independent standard normals $\eta_{2-\ell_T},\ldots,\eta_T$, independent of the data and of all fitting randomness (collectively denoted by $\mathcal D_T$), and form their moving average
\begin{equation}\label{eq:weights}
 \xi_{t,T}=\ell_T^{-1/2}\sum_{j=0}^{\ell_T-1}\eta_{t-j},
 \qquad 1\le t\le T.
\end{equation}
Let $\Prb^*$ and $\E^*$ be probability and expectation over the multipliers given $\mathcal D_T$.
Each $\xi_{t,T}$ is standard normal, and their covariance is the Bartlett kernel,
\begin{equation}\label{eq:Bartlett}
 \E^*(\xi_{t,T}\xi_{t',T})=\omega_{\ell_T}(t-t'),
 \qquad \omega_\ell(j)=(1-|j|/\ell)_+.
\end{equation}
The feasible bootstrap process is
\begin{equation}\label{eq:bootprocesses}
 \widehat Z_T^*(a)=\frac1{\sqrt T}\sum_{t=1}^T\xi_{t,T}\psihat_{t,a}.
\end{equation}
The \emph{same} weights $(\xi_{t,T})_t$ multiply every horizon and shock size, so the bootstrap accounts for dependence across $(h,\delta)$.
Given $\mathcal D_T$, the process is centered Gaussian with covariance kernel
\begin{equation}\label{eq:feasiblecov}
 \Ghat_T^f(a,b)=\frac1T\sum_{t,t'=1}^T \omega_{\ell_T}(t-t')\,
                         \psihat_{t,a}\psihat_{t',b}.
\end{equation}
On the diagonal, $\Ghat_T^f(a,a)$ is the \citet{newey1987} estimator of the long-run variance $\Gamma(a,a)$ with $\ell_T-1$ positive lags.
Off the diagonal, it estimates the corresponding long-run cross-covariance.
The construction avoids explicit computation of the full kernel.
With independent multipliers, the covariance kernel would contain only contemporaneous terms and would therefore fail to account for the serial correlation typically present in local projection scores.

Write $\cL^*$ for a conditional law given $\mathcal D_T$ and $\dBL$ for the bounded-Lipschitz distance between laws on $\cC$.\footnote{%
    The distance $\dBL(\mu,\nu)=\sup_F\left|\int F\,d\mu-\int F\,d\nu\right|$ metrizes weak convergence.
    The supremum is over functions $F\colon\cC\to\R$ with sup norm and Lipschitz constant at most one.
    The common continuous versions make the processes Borel random elements of $\cC$, so their conditional laws and this distance are measurable.}

\begin{theorem}[Feasible multiplier law and covariance]\label{th:feasibleboot}
Suppose the assumptions of Theorem~\ref{th:ual} hold, Assumption~\ref{as:oracle} holds with $q_0>4$, and $\ell_T$ satisfies \eqref{eq:bandwidth}.
Then
\begin{equation}\label{eq:feasiblebootresult}
 \dBL\{\cL^*(\widehat Z_T^*),\cL(Z)\}\pto0,
 \qquad
 \sup_{a,b\in\cA}|\Ghat_T^f(a,b)-\Gamma(a,b)|\pto0.
\end{equation}
\end{theorem}

Lemma~\ref{lem:oracleboot} (Appendix~\ref{app:oracleboot}) establishes the validity of the oracle bootstrap by adapting the arguments of \citet{doukhan2015} and \citet{bucher2016} to the unbounded H\"older score class of Assumption~\ref{as:oracle}.
The condition $q_0>4$ controls the covariance of lagged score products.

Under either alternative of Assumption~\ref{as:product}, the bootstrap requires no first-stage rates beyond those of Theorem~\ref{th:ual}.
With common multipliers, the feasible and oracle processes differ by a weighted sum of $A+B-C$ in \eqref{eq:decomp} and a centering term (Appendix~\ref{app:replacement}).
Lemma~\ref{lem:weighted} bounds centered weighted sums using only the marginal moments of the multipliers, so their serial dependence introduces no bandwidth factor into the first-stage error bounds.
The term from centering at $\thhat$ in place of $\theta$ is $\Op(\sqrt{\ell_T/T})=\op(1)$.

\section{Simultaneous Inference}\label{sec:inference}

I use the Gaussian limit for the estimated surface and its bootstrap approximation established in Theorems~\ref{th:fclt} and~\ref{th:feasibleboot} to construct simultaneous confidence bands and joint tests of restrictions on the surface.
I first develop simultaneous inference for the impulse response surface and its linear transformations, and then consider restrictions whose weights depend on estimated moments.

\subsection{Simultaneous inference for linear transformations}\label{sec:jointtests}

The same linear map can be applied to the estimated surface, the fitted scores, and the bootstrap process.
Let $\mathcal B$ be a nonempty compact metric space indexing the transformed surface, and fix a finite integer $J$.
At each $b\in\mathcal B$, the transformation combines the response coordinates $a_1(b),\ldots,a_J(b)\in\cA$ with weights $\lambda_1(b),\ldots,\lambda_J(b)\in\R$.
For a surface $z$, the transformed surface is
\begin{equation}\label{eq:restriction-map}
 (\mathcal Rz)(b)=\sum_{j=1}^J \lambda_j(b)\,z\{a_j(b)\},
 \qquad
 C_{\mathcal R}=\sup_{b\in\mathcal B}\sum_{j=1}^J|\lambda_j(b)|.
\end{equation}
For a known function $\rho:\mathcal B\to\R$, the joint null is
\begin{equation}\label{eq:general-null}
 H_0^{\mathcal R}:
 (\mathcal R\theta)(b)=\rho(b)\quad\text{for every }b\in\mathcal B.
\end{equation}
The weight functions are known and do not require estimation. 
Any unknown coefficients under the null must therefore cancel within the linear combinations of responses (Section~\ref{sec:shape-tests}).

\paragraph{Limiting distribution.}
If the $\lambda_j$ and $a_j$ are continuous, $\mathcal R$ is a bounded linear map from $\cC$ into $C(\mathcal B)$ with $\norm{\mathcal Rz}_\infty\le C_{\mathcal R}\norm{z}_\infty$.
Theorem~\ref{th:fclt} and continuous mapping then give $\sqrt T\,\mathcal R(\thhat-\theta)\Rightarrow\mathcal RZ$ in $C(\mathcal B)$, a centered Gaussian process with covariance kernel and standard deviation
\begin{equation}\label{eq:contrastcov}
 \Gamma_{\mathcal R}(b,b')
 =\sum_{j,l=1}^J \lambda_j(b)\lambda_l(b')\,
       \Gamma\{a_j(b),a_l(b')\},
 \qquad
 \sigma_{\mathcal R}(b)=\{\Gamma_{\mathcal R}(b,b)\}^{1/2}.
\end{equation}

If $0\in\Delta$, the true score vanishes at $\delta=0$, so the long-run variance of an individual response approaches zero as $\delta\to0$.
The uniform covariance consistency in Theorem~\ref{th:feasibleboot} controls absolute estimation errors but does not guarantee that relative errors vanish near zero.
Moreover, responses with positive long-run variances can combine into a transformed response with zero long-run variance.

\begin{assumption}[Linear transformation]
\phantomsection\label{as:restriction}
\begin{enumerate}[label=(\roman*)]
\item The maps $\lambda_j:\mathcal B\to\R$ and $a_j:\mathcal B\to\cA$ are continuous, where the horizon coordinate of $\cA$ has the discrete topology.
\item Every shock size used by the maps $a_j$ is bounded away from zero.
\item The long-run standard deviations of the transformed responses are bounded away from zero,
\begin{equation}\label{eq:contrastvariance}
 \inf_{b\in\mathcal B}\sigma_{\mathcal R}(b)>0.
\end{equation}
\end{enumerate}
\end{assumption}

Covariance matrices for finite collections of transformed responses are not required to be nonsingular.

\paragraph{Confidence bands and tests.}
The fitted scores are transformed in the same way,
\begin{equation}\label{eq:contrastscores}
 \widehat\chi_{t,b}=\sum_{j=1}^J \lambda_j(b)\,\psihat_{t,a_j(b)},
 \qquad
 (\mathcal R\widehat Z_T^*)(b)
 =\frac1{\sqrt T}\sum_{t=1}^T\xi_{t,T}\,\widehat\chi_{t,b}.
\end{equation}
Given the data, $\mathcal R\widehat Z_T^*$ has covariance
\begin{equation}\label{eq:contrastcovhat}
 \Ghat_T^{\mathcal R}(b,b')
 =\frac1T\sum_{t,t'=1}^T\omega_{\ell_T}(t-t')\,\widehat\chi_{t,b}\widehat\chi_{t',b'},
\end{equation}
the Newey--West estimator of $\Gamma_{\mathcal R}$.
The scale is
\begin{equation}\label{eq:contraststudentizer}
 \widehat\sigma_{\mathcal R,T}(b)
 =\left\{\max\big\{\Ghat_T^{\mathcal R}(b,b),\varepsilon_T^2\big\}\right\}^{1/2},
\end{equation}
where $\varepsilon_T>0$ is deterministic and $\varepsilon_T\to0$.
By Theorem~\ref{th:feasibleboot} and Assumption~\ref{as:restriction}, the variance floor is inactive at every $b\in\mathcal B$ with probability approaching one.

Let $\widehat c^{\mathcal R}_{T,1-\tau}$ be the conditional $(1-\tau)$ quantile, $0<\tau<1$, of the bootstrap statistic
\begin{equation}\label{eq:contrastbootstat}
 S_T^{\mathcal R,*}=\sup_{b\in\mathcal B}
 \frac{|(\mathcal R\widehat Z_T^*)(b)|}{\widehat\sigma_{\mathcal R,T}(b)}.
\end{equation}
The simultaneous confidence band for $\mathcal R\theta$ is
\begin{equation}\label{eq:band}
 \mathrm{CB}^{\mathcal R}_{T,1-\tau}(b)
 =(\mathcal R\thhat)(b)\pm
 \frac{\widehat c^{\mathcal R}_{T,1-\tau}\widehat\sigma_{\mathcal R,T}(b)}{\sqrt T},
 \qquad b\in\mathcal B.
\end{equation}
The test of \eqref{eq:general-null} rejects when $\rho(b)$ lies outside the band for some $b\in\mathcal B$, or equivalently when $S_T^{\mathcal R}>\widehat c^{\mathcal R}_{T,1-\tau}$, where
\begin{equation}\label{eq:contrasttest}
 S_T^{\mathcal R}=\sup_{b\in\mathcal B}
 \frac{\sqrt T\,|(\mathcal R\thhat)(b)-\rho(b)|}{\widehat\sigma_{\mathcal R,T}(b)}.
\end{equation}
The bootstrap $p$-value is
\begin{equation}\label{eq:bootstrap-pvalue}
 p_T^{\mathcal R}=\Prb^*\{S_T^{\mathcal R,*}\ge S_T^{\mathcal R}\}.
\end{equation}
The bootstrap process imitates the centered sampling error $\sqrt T\,\mathcal R(\thhat-\theta)$, so the null does not need to be imposed on the bootstrap.

\begin{corollary}[Simultaneous confidence bands and joint tests]\label{th:simultaneous}
Suppose the assumptions of Theorem~\ref{th:feasibleboot} and Assumption~\ref{as:restriction} hold.
Then
\begin{equation}\label{eq:bandcoverage}
 \Prb\{(\mathcal R\theta)(b)\in\mathrm{CB}^{\mathcal R}_{T,1-\tau}(b)
       \text{ for every }b\in\mathcal B\}\longrightarrow1-\tau.
\end{equation}
The maximum half-width of the band is $\Op(T^{-1/2})$.
Under $H_0^{\mathcal R}$,
\begin{equation}\label{eq:testsize}
 \Prb\{S_T^{\mathcal R}>\widehat c^{\mathcal R}_{T,1-\tau}\}
 \longrightarrow\tau,
 \qquad p_T^{\mathcal R}\Rightarrow\operatorname{Unif}[0,1].
\end{equation}
At any fixed alternative satisfying these conditions, with a bounded departure $\mathcal R\theta-\rho$ that is nonzero at some $b\in\mathcal B$, the rejection probability tends to one and $p_T^{\mathcal R}\pto0$.
\end{corollary}

With asymptotic probability at least $1-\tau$, the restriction fails at all points $b$ for which $\rho(b)$ lies outside the band.
Appendix~\ref{app:simultaneous} establishes the coverage and testing results using the same limiting supremum distribution.

\subsection{Bands for the surface and shape restrictions}\label{sec:shape-tests}

\paragraph{Bands for the impulse response surface.}
Choose a nonempty horizon set $\cH_{\mathrm I}\subseteq\cH$ and a nonempty compact shock set $\Delta_{\mathrm I}\subseteq\Delta$ bounded away from zero, and let $\cA_{\mathrm I}=\cH_{\mathrm I}\times\Delta_{\mathrm I}$ be the \emph{inference domain}.
Taking $\mathcal B=\cA_{\mathrm I}$, $J=1$, $a_1(b)=b$, and $\lambda_1=1$ gives $(\mathcal Rz)(b)=z(b)$.
The remaining requirement in Assumption~\ref{as:restriction} is that the long-run variances of the responses be bounded away from zero on $\cA_{\mathrm I}$.
Estimation is carried out on $\cA$, whereas simultaneous coverage concerns $\cA_{\mathrm I}$.

\paragraph{Proportionality.}
Fix a benchmark $\delta_0\in\Delta\setminus\{0\}$, a nonempty horizon set $\cH_{\mathrm{prop}}\subseteq\cH$, and a nonempty compact $\Delta_{\mathrm{prop}}\subseteq\Delta$ such that
\begin{equation}\label{eq:linearity-domain}
 \inf_{\delta\in\Delta_{\mathrm{prop}}}|\delta|>0,
 \qquad
 \inf_{\delta\in\Delta_{\mathrm{prop}}}|\delta-\delta_0|>0.
\end{equation}
Let $\mathcal B_{\mathrm{prop}}=\cH_{\mathrm{prop}}\times\Delta_{\mathrm{prop}}$.
The null is that there are coefficients $(\beta_h)_{h\in\cH_{\mathrm{prop}}}$ such that responses are proportional to shock size on this domain and at the benchmark,
\begin{equation}\label{eq:linearity-null}
 \begin{aligned}
 H_0^{\mathrm{prop}}:
 \theta_h(\delta)=\beta_h\delta
 \quad&\text{for all }h\in\cH_{\mathrm{prop}},\\
 &\delta\in\Delta_{\mathrm{prop}}\cup\{\delta_0\}.
 \end{aligned}
\end{equation}
Since $\delta_0\ne0$, the slope under the null must be $\beta_h=\theta_h(\delta_0)/\delta_0$, so the null is equivalent to
\begin{equation}\label{eq:linearity-contrast}
 (\mathcal R_{\mathrm{prop}}\theta)_h(\delta)=0
 \quad\text{on }\mathcal B_{\mathrm{prop}},
 \qquad
 (\mathcal R_{\mathrm{prop}}z)_h(\delta)
 =z_h(\delta)-\frac{\delta}{\delta_0}z_h(\delta_0).
\end{equation}
The null concerns the average impulse response surface, rather than requiring the conditional mean $g_{0,h}$ to be linear in its first argument.
The second condition in \eqref{eq:linearity-domain} excludes the benchmark, where the deviation from proportionality vanishes by construction.

\paragraph{Sign symmetry.}
Choose a nonempty horizon set $\cH_{\mathrm{sym}}\subseteq\cH$ and a nonempty compact set of positive magnitudes $\Delta_{\mathrm{sym}}\subset(0,\infty)$ such that
\begin{equation}\label{eq:symmetry-domain}
 \inf_{\delta\in\Delta_{\mathrm{sym}}}\delta>0,
 \qquad
 \Delta_{\mathrm{sym}}\cup(-\Delta_{\mathrm{sym}})\subseteq\Delta.
\end{equation}
For $\mathcal B_{\mathrm{sym}}=\cH_{\mathrm{sym}}\times\Delta_{\mathrm{sym}}$, define
\begin{equation}\label{eq:symmetry-contrast}
 \begin{aligned}
 (\mathcal R_{\mathrm{sym}}z)_h(\delta)&=z_h(\delta)+z_h(-\delta),\\
 H_0^{\mathrm{sym}}:\quad
 (\mathcal R_{\mathrm{sym}}\theta)_h(\delta)&=0
 \quad\text{on }\mathcal B_{\mathrm{sym}}.
 \end{aligned}
\end{equation}
\citet{kilian2011} test an analogous sign-symmetry restriction for their structural impulse responses, jointly across horizons at a fixed shock magnitude.
I test sign symmetry of the average-shift responses jointly over the selected horizons and a compact set of magnitudes.

\paragraph{Joint inference.}
Both maps satisfy conditions~(i) and~(ii) of Assumption~\ref{as:restriction}; under condition~(iii), Corollary~\ref{th:simultaneous} applies.
One can also test the null by constructing a simultaneous band covering all responses used in the restrictions and rejecting when the band contains no surface satisfying the null.
Such a test may be conservative, whereas studentizing the deviations from the restrictions directly as in \eqref{eq:contraststudentizer} accounts for the covariance between the responses being compared, including the sampling error in the estimated slope $\thhat_h(\delta_0)/\delta_0$ for proportionality.
Several families of restrictions can be tested jointly by taking $\mathcal B$ to be the disjoint union of their index sets.
For families involving fewer than $J$ coordinates, assign zero weights to the additional coordinates, which are chosen to satisfy Assumption~\ref{as:restriction}.
A common multiplier vector across families in each replication preserves their dependence in the bootstrap.

\subsection{Restrictions involving estimated moments}\label{sec:estimated-restrictions}

In some shape restrictions, eliminating the unknown coefficients under the null yields deviations from the restrictions expressed as linear combinations of responses, with weights that depend on population moments of the shocked variable.
These moments must also be estimated.
For example, the additive kink specification
\[
 g_{0,h}(x,z)=b_hx+c_h|x|+m_h(z)
\]
implies the restriction
\begin{equation}\label{eq:kink-null}
 \theta_h(\delta)=b_h\delta+c_h\zeta(\delta),
 \qquad \zeta(\delta)=\E f_\delta(X),\qquad f_\delta(x)=|x+\delta|-|x|.
\end{equation}
A shift may move observations from one side of the kink to the other, so the average response need not be piecewise linear in $\delta$.

Fix two benchmarks $\pm a\in\Delta$ with $a>0$ and $\Prb(|X|<a)>0$.
Evaluating \eqref{eq:kink-null} at the benchmarks gives $M_\zeta v_h=\Theta_h$, where
\[
 M_\zeta=\begin{pmatrix}a&\zeta(a)\\-a&\zeta(-a)\end{pmatrix},\qquad
 v_h=\begin{pmatrix}b_h\\c_h\end{pmatrix},\qquad
 \Theta_h=\begin{pmatrix}\theta_h(a)\\\theta_h(-a)\end{pmatrix}.
\]
The determinant is $2a\E[(a-|X|)_+]>0$, so the benchmarks define $v_h=M_\zeta^{-1}\Theta_h$ under both the null and fixed alternatives.
For a nonempty horizon set $\cH_{\mathrm I}\subseteq\cH$ and a nonempty compact $I\subseteq\Delta$ bounded away from $0$ and $\pm a$, let $\mathcal B=\cH_{\mathrm I}\times I$.
The null that there are coefficients $(b_h,c_h)_{h\in\cH_{\mathrm I}}$ satisfying \eqref{eq:kink-null} on $\mathcal B$ and at the benchmarks is equivalent to $C_h(\delta)=0$ on $\mathcal B$, where
\begin{equation}\label{eq:kink-contrast}
 C_h(\delta)=\theta_h(\delta)-w(\delta)\Theta_h,
 \qquad w(\delta)=(w_+(\delta),w_-(\delta))=(\delta,\zeta(\delta))M_\zeta^{-1}.
\end{equation}
To estimate the deviation from the kink restriction, substitute $\thhat$ for $\theta$ and $\widehat\zeta(\delta)=T^{-1}\sum_t f_\delta(X_t)$ for $\zeta(\delta)$, using the same anchors to estimate both.
On the event that $M_{\widehat\zeta}$ is singular, which has probability tending to zero, set the estimated benchmark coefficients and weights to zero.

Let $u_{t,\delta}=f_\delta(X_t)-\zeta(\delta)$ and $\psi_{t,h,\delta}=\psi_{h,\delta}(W_t)$.
The score for $C_h(\delta)$ is
\begin{equation}\label{eq:kink-score}
 \begin{split}
 \chi_{t,h,\delta}={}&\psi_{t,h,\delta}
     -w_+(\delta)\psi_{t,h,a}-w_-(\delta)\psi_{t,h,-a}\\
 &-c_h\{u_{t,\delta}-w_+(\delta)u_{t,a}-w_-(\delta)u_{t,-a}\}.
 \end{split}
\end{equation}
The last term accounts for estimation error in $\widehat\zeta$, both at the comparison shock and at the benchmarks.
Form $\widehat\chi_{t,h,\delta}$ by substituting the fitted response scores, $f_\delta(X_t)-\widehat\zeta(\delta)$, and the estimated weights and $c_h$ into \eqref{eq:kink-score}.
Use these scores in \eqref{eq:contrastcovhat} and in the multiplier sum in \eqref{eq:contrastscores}.
The band and test are as in Section~\ref{sec:jointtests}, with $\widehat C$ in place of $\mathcal R\thhat$, the adjusted multiplier process in place of $\mathcal R\widehat Z_T^*$, and $\rho=0$ for the kink test.

\begin{corollary}[Kink restrictions with empirical moments]\label{th:estimated-restrictions}
Suppose the assumptions of Theorem~\ref{th:feasibleboot} and the benchmark and domain conditions above. 
Suppose, for finite $L_g$ and some $\gamma>0$,
\[
 \max_h\E|g_{0,h}(X+\delta,Z)-g_{0,h}(X+\delta',Z)|
 \le L_g|\delta-\delta'|^\gamma,\qquad \delta,\delta'\in\Delta,
\]
and assume
\[
 \inf_{(h,\delta)\in\mathcal B}
 \sum_{j\in\Z}\Cov(\chi_{0,h,\delta},\chi_{j,h,\delta})>0.
\]
Then the band based on the centered fitted adjusted scores has simultaneous coverage of $C$ tending to $1-\tau$ and maximum half-width $\Op(T^{-1/2})$.
The corresponding sup-$t$ test of $C=0$ has asymptotic size $\tau$ and a bootstrap $p$-value converging to $\operatorname{Unif}[0,1]$ under the null.
At fixed nonzero departures satisfying these conditions, the rejection probability tends to one and the $p$-value tends to zero in probability.
\end{corollary}

The proof (Appendix~\ref{app:kinkproof}) also covers shock sizes and benchmarks expressed in units of an estimated scale, such as the sample standard deviation used in the empirical application.

\subsection{Computation}\label{sec:inference-computation}

In implementation, each supremum is replaced with a maximum over a finite grid and each conditional quantile or probability with its empirical counterpart computed from finitely many multiplier draws.
Let the nonempty, finite, deterministic grid $\mathcal B_T\subseteq\mathcal B$ satisfy
\begin{equation}\label{eq:inference-grid}
 d_T:=\sup_{b\in\mathcal B}\inf_{b'\in\mathcal B_T}
                d_{\mathcal B}(b,b')\longrightarrow0,
\end{equation}
where $d_{\mathcal B}$ is the metric of $\mathcal B$.
Fix a deterministic number $N_T$ of bootstrap replications.
\begin{enumerate}[label=\arabic*.]
\item Fit the nuisances once and store the fitted scores \eqref{eq:fittedscores} at every coordinate the grid requires, including any benchmarks and opposite shocks used in the restrictions.
\item Store the transformed fitted scores $\widehat\chi_{t,b}$ in a matrix $\widehat\Xi$ with $T$ rows and one column per grid point, and compute their scales by \eqref{eq:contrastcovhat}--\eqref{eq:contraststudentizer}.
For the surface band, use the fitted response scores directly.
\item For $r=1,\ldots,N_T$, draw an independent multiplier vector $\xi$ by \eqref{eq:weights}, form $T^{-1/2}\widehat\Xi^\top\xi$, and record the maximum of the absolute studentized entries, holding the scales fixed.
Use the same vector for all shock sizes, horizons, and restrictions.
\item Take the empirical $(1-\tau)$ quantile of the $N_T$ maxima as the critical value.
When testing, reject if the observed sup-$t$ statistic on the same grid exceeds this value.
Estimate the $p$-value by the fraction of bootstrap maxima at least as large as the observed statistic.
\end{enumerate}

\begin{corollary}[Numerical approximation]\label{th:inference-grid}
Under the assumptions of Corollary~\ref{th:simultaneous} or Corollary~\ref{th:estimated-restrictions}, as appropriate, suppose \eqref{eq:inference-grid} holds and $N_T\to\infty$.
The empirical grid critical value preserves simultaneous coverage for the band defined on all of $\mathcal B$.
The size and $p$-value conclusions under the null continue to hold when both suprema are replaced by grid maxima and the $p$-value is estimated by the empirical fraction in step~4.
The gridded test is moreover consistent, with estimated $p$-value tending to zero, whenever the departure from the null is continuous and nonzero somewhere.
Here all probabilities are with respect to both the data and the multiplier draws.
\end{corollary}

No rate is imposed on the grid mesh or on $N_T$ relative to $T$.
The grid is used to compute the critical value, while asymptotic coverage holds on all of $\mathcal B$ for the band evaluated using its center and scale at each $b$.
Extending the coverage result to interpolated band endpoints would additionally require controlling variation in the target between grid points.

\section{Simulations}\label{sec:simulations}

I study the coverage of the simultaneous bands and the size and power of the tests of proportionality and sign symmetry.
To vary the degree of nonlinearity, I introduce a parameter $\lambda$ multiplying the two hinge terms in the sign model of \citet{goncalves2026},
\begin{equation}\label{eq:simulation-dgp}
\begin{aligned}
x_t&=0.3x_{t-1}+0.3y_{t-1}+\varepsilon_{1t},\\
y_t&=0.5x_t+0.3x_{t-1}+0.5y_{t-1}
      -0.4\lambda\max\{x_t,0\}-0.3\lambda\max\{x_{t-1},0\}+\varepsilon_{2t},
\end{aligned}
\end{equation}
where the innovations are independent across equations and over time.
I draw the innovations either from a standardized Student distribution, $\sqrt{0.8}\,t_{10}$, or from a standard Gaussian distribution.
Both distributions have unit variance, but for any nonzero shift the conditional density ratio is bounded under Student innovations and unbounded under Gaussian innovations.
I take $Y_{t+h}=y_{t+h}$, $X_t=x_t$, and $Z_t=(x_{t-1},y_{t-1})'$.
Holding $Z_t$ fixed, a shift in $x_t$ by $\delta$ is equivalent to a shift in $\varepsilon_{1t}$ by $\delta$, so that $\theta_h(\delta)$ measures the average causal effect of this innovation shift on $y_{t+h}$.

\begin{figure}[!htbp]
\centering
\pdfximage width\linewidth {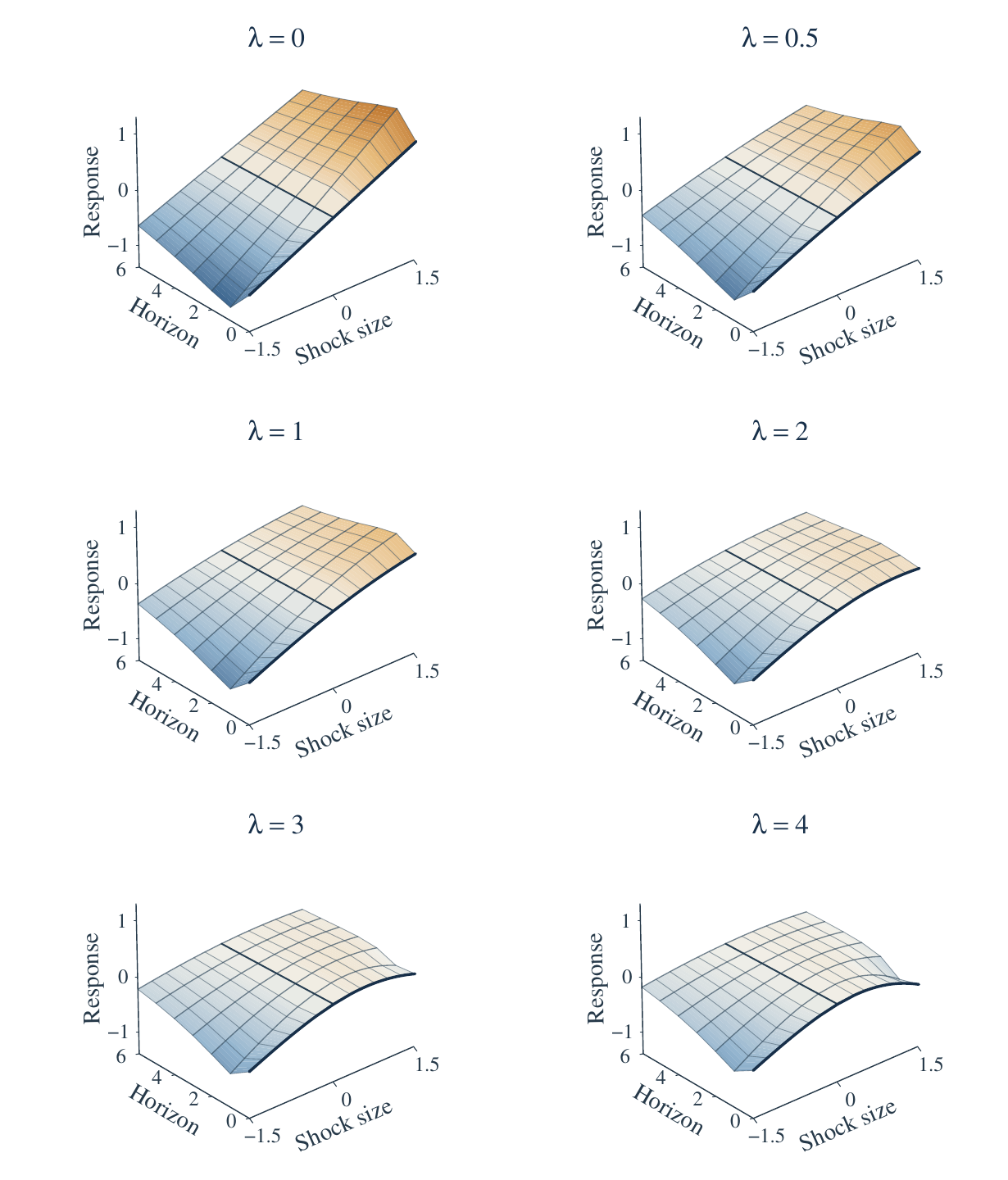}
\pdfrefximage\pdflastximage
\caption{Population impulse response surfaces under Gaussian innovations for increasing values of the nonlinearity parameter $\lambda$.
    All panels share the same scales, with negative responses in blue and positive responses in orange.}
\label{fig:gaussian-simulation-surface}
\end{figure}

I set $\lambda\in\{0,0.5,1,2,3,4\}$.
Both null hypotheses hold in the linear model ($\lambda=0$) and fail for $\lambda>0$.
At $\lambda=1$, the specification with standardized Student innovations reproduces the original sign model.\footnote{%
    For each fixed $\lambda\in[0,4]$ and either innovation law, Appendix~\ref{app:series-sign} verifies geometric $\beta$-mixing, oracle regularity with $q_0=6$ and the variance bounds for studentization.
    Corollaries~\ref{cor:series-sign} and~\ref{cor:series-studentization} apply to the series estimator of Proposition~\ref{prop:series}, used in Table~\ref{tab:series-simulation}.
    For the screened and penalized spline fits in Table~\ref{tab:nlo-simulation} and Section~\ref{sec:application}, I maintain the first-stage conditions as assumptions.}
The impact slope in $x_t$ is $0.5$ for $x_t<0$ and $0.5-0.4\lambda$ for $x_t>0$.
Figure~\ref{fig:gaussian-simulation-surface} plots the population impulse response surfaces under Gaussian innovations.
As $\lambda$ increases, the impact response bends downward.
At $\lambda=4$, shifts of $-1.5$ and $+1.5$ both lower $y_t$ on average.

For each combination of $\lambda$, sample size $T\in\{250,500,1000,2000\}$, and innovation distribution, I use 1,000 Monte Carlo replications with a burn-in of 1,000 periods.\footnote{The simulations were performed on the Wake Forest University DEAC Cluster \citep{WakeHPC}.}
For each sample size and replication, I hold the innovation percentiles in both equations and the bootstrap seed fixed across values of $\lambda$ and innovation laws.
I estimate the surface at horizons $h=0,\ldots,6$ and shock sizes $\delta=\pm0.30,\pm0.35,\ldots,\pm1.50$, giving 350 coordinates in total.

I use $K=20$ neighbors-left-out folds.
Both first stages share a core dictionary consisting of the full quadratic polynomial and additive natural cubic splines in $(x_t,x_{t-1},y_{t-1})$.
The set of candidate spline interactions expands with $T$.
For each horizon I estimate $g_{0,h}$ by least squares with a ridge penalty on the interactions.
I estimate $\alpha_{0,\delta}$ by penalized minimum distance \citep{chernozhukov2022adml}, imposing exact balance on the core and a LASSO penalty on the interactions and additional spline terms.
Three-fold blocked cross-validation within each training sample determines the LASSO penalty.
In both fits, I exclude terms with negligible variance or insufficient effective support after partialling out the core.
See the replication code for implementation details.

I use 9,999 dependent multiplier draws per replication, with bandwidth $\ell_T=\lfloor T^{1/4}\rfloor$, and set $\varepsilon_T=T^{-1}$ in \eqref{eq:contraststudentizer}.
I construct 95\% simultaneous bands and conduct the joint tests at the 5\% level.
The proportionality test uses the benchmark $\delta_0=1$ and comparison shocks satisfying $|\delta-1|\ge0.2$, while the sign-symmetry test uses all positive shock sizes on the grid.
Both tests are joint over all seven horizons.

\begin{table}[!htb]
\centering\small\singlespacing
\caption{Simultaneous coverage and joint-test rejection frequencies (percent)}
\label{tab:nlo-simulation}
\begin{tabular}{rr@{\hspace{2em}}rrr@{\hspace{2em}}rrr}
\hline\hline
& & \multicolumn{3}{c}{Standardized $t_{10}$ innovations} & \multicolumn{3}{c}{Gaussian innovations} \\
\cline{3-5}\cline{6-8}
$\lambda$ & $T$ & Coverage & Prop. & Sym. & Coverage & Prop. & Sym. \\
\hline
0 & 250 & 94.5 & 3.4 & 3.2 & 93.9 & 3.4 & 3.4 \\
 & 500 & 95.3 & 5.0 & 4.4 & 94.7 & 5.5 & 5.2 \\
 & 1000 & 95.1 & 5.4 & 3.4 & 94.7 & 5.8 & 3.7 \\
 & 2000 & 95.6 & 6.2 & 5.6 & 94.9 & 5.5 & 4.4 \\
\noalign{\smallskip}
0.5 & 250 & 94.0 & 4.8 & 5.4 & 93.6 & 4.4 & 4.0 \\
 & 500 & 94.9 & 10.0 & 12.3 & 95.0 & 8.4 & 9.3 \\
 & 1000 & 95.9 & 26.3 & 24.4 & 94.4 & 18.3 & 18.9 \\
 & 2000 & 95.5 & 51.3 & 51.0 & 94.0 & 33.6 & 36.7 \\
\noalign{\smallskip}
1 & 250 & 93.8 & 12.1 & 11.9 & 92.8 & 9.7 & 9.2 \\
 & 500 & 93.9 & 32.9 & 35.9 & 93.8 & 25.2 & 26.8 \\
 & 1000 & 94.7 & 76.6 & 74.7 & 93.9 & 60.5 & 59.9 \\
 & 2000 & 95.0 & 98.9 & 98.9 & 93.3 & 91.0 & 92.8 \\
\noalign{\smallskip}
2 & 250 & 92.9 & 31.6 & 33.8 & 92.2 & 24.1 & 27.7 \\
 & 500 & 92.2 & 77.4 & 80.6 & 93.0 & 66.9 & 70.5 \\
 & 1000 & 94.0 & 98.6 & 98.9 & 93.1 & 97.9 & 97.9 \\
 & 2000 & 93.7 & 100.0 & 100.0 & 93.0 & 99.9 & 99.9 \\
\noalign{\smallskip}
3 & 250 & 92.6 & 47.2 & 52.9 & 92.9 & 43.6 & 44.9 \\
 & 500 & 91.7 & 89.0 & 91.1 & 92.4 & 86.7 & 88.7 \\
 & 1000 & 93.3 & 99.5 & 99.6 & 92.6 & 99.6 & 99.7 \\
 & 2000 & 94.1 & 100.0 & 100.0 & 92.9 & 100.0 & 100.0 \\
\noalign{\smallskip}
4 & 250 & 92.5 & 57.5 & 57.8 & 91.9 & 53.8 & 54.9 \\
 & 500 & 90.7 & 91.8 & 93.2 & 92.4 & 91.6 & 92.5 \\
 & 1000 & 93.2 & 99.7 & 99.8 & 93.7 & 99.8 & 99.8 \\
 & 2000 & 94.7 & 100.0 & 100.0 & 93.0 & 100.0 & 100.0 \\
\hline\hline
\end{tabular}
\par\medskip
\begin{minipage}{0.96\linewidth}\footnotesize
Each cell uses 1,000 replications. Monte Carlo standard errors are at most 1.6 percentage points.
Coverage is simultaneous over all shock sizes and horizons. Prop. and Sym. give rejection frequencies for proportionality and sign symmetry. Both nulls hold at $\lambda=0$.
\end{minipage}
\end{table}

In the linear model, simultaneous coverage and the rejection frequencies of both tests are close to their nominal levels under either innovation law (Table~\ref{tab:nlo-simulation}).
Coverage remains close to nominal under mild nonlinearity but falls short under strong nonlinearity.
This shortfall narrows in larger samples under Student innovations and is more persistent under Gaussian innovations.

Power is similar for the two tests and generally increases with sample size and the degree of nonlinearity.
In the largest samples, both tests almost always detect strong departures but often miss the weakest ones.
Power against mild to moderate departures is generally higher under Student innovations.

With the series fits (Table~\ref{tab:series-simulation}), coverage is less sensitive to the degree of nonlinearity.
The spline fits generally yield higher power against moderate departures, particularly under Student innovations.

\section{Empirical Illustration}\label{sec:application}

A large literature in finance studies how the arrival of new information alters expectations of future volatility.
The news impact curve of \citet{engle1993} gives next-period conditional variance as a function of the current return innovation, with other information held fixed.
Its shape matters for volatility forecasts used in derivative pricing and risk management.
Their partially nonparametric estimates indicate that negative innovations are followed by higher volatility than positive innovations of the same magnitude, especially when the innovations are large.
This asymmetry is accommodated by several widely used models of conditional volatility \citep{nelson1991,glosten1993}.
\citet{hibbert2008} document a related asymmetry in the relationship between equity returns and changes in implied volatility, while \citet{chen2011} show that the shape of the news impact curve varies with the forecast horizon.
A remaining question is whether simple parametric specifications that allow for asymmetry adequately describe the return--volatility relationship across different return magnitudes and horizons and, if not, where these specifications fail.

I address this question by studying the relationship between daily S\&P~500 returns and the VIX, which measures the 30-day volatility outlook implied by S\&P~500 option prices \citep{whaley2009}.
The impulse response surface obtained using semiparametric local projections can be viewed as a dynamic, average-shift analogue of the news impact curve.
The joint tests assess whether the shape of this surface satisfies the restrictions implied by familiar parametric specifications, including those with different slopes for positive and negative returns.
When a restriction is rejected, simultaneous confidence bands identify the return shifts and horizons at which departures from it are statistically significant, accounting for the multiplicity of comparisons.

I consider three restrictions on the shape of the impulse response surface.
The first two are linearity, $\theta_h(\delta)=\beta_h\delta$, and sign symmetry, $\theta_h(\delta)=-\theta_h(-\delta)$.\footnote{%
    Here symmetry means that the impulse response is odd in the shift. 
    In the conventional definition of a symmetric news impact curve, the conditional variance is even in the return innovation.
    }
In the EGARCH model of \citet{nelson1991}, the news term in log conditional variance is linear in the standardized return innovation and its centered absolute value.
Motivated by this piecewise-linear form, I allow the conditional mean in the third specification to have a different constant slope in returns on either side of zero.
I test the restriction \eqref{eq:kink-null} implied by the additive kink specification using Corollary~\ref{th:estimated-restrictions}.
I assess each of the three restrictions using a sup-$t$ test jointly over return shifts and horizons.

The data consist of daily closing values of the S\&P~500 index (SPX) and the VIX from 1990 to 2026, yielding a common estimation sample of $T=9{,}260$ observations across all horizons.\footnote{%
    I obtain SPX closes from Yahoo Finance (\texttt{\textasciicircum{}GSPC}) and VIX closes from FRED (\texttt{VIXCLS}).
    The series overlap on 9,278 trading days from January~2, 1990, through November~6, 2026.
    After constructing lags and leads, I drop the earliest usable anchors to form equal-length folds, leaving an estimation sample from January~12, 1990, through October~23, 2026.}
To make returns comparable across periods of high and low market volatility, I normalize daily log returns by the daily equivalent of lagged implied volatility:
\[
X_t=\frac{100\,\Delta\ln\mathrm{SPX}_t}
{\mathrm{VIX}_{t-1}/\sqrt{252}}.
\]
A unit shift in $X_t$ corresponds to a log return shift of $\mathrm{VIX}_{t-1}/\sqrt{252}$ percentage points.
The outcome is the cumulative log change in the VIX from the close of day $t-1$ through the close of day $t+h$,
\[
Y_{t+h}=100(\ln\mathrm{VIX}_{t+h}-\ln\mathrm{VIX}_{t-1}),
\qquad h=0,\ldots,10.
\]
The estimates describe how implied volatility varies with equity returns after conditioning on lagged market variables.
I give these estimates a correlational interpretation, rather than interpreting them causally.\footnote{%
    Related empirical studies of return--volatility asymmetry include \citet{fleming1995}, \citet{giot2005}, and \citet{hibbert2008}.
    In particular, \citet{whaley2009} explicitly gives his estimates of this relationship a correlational interpretation.
    The leverage and volatility feedback hypotheses both imply a negative return--volatility relationship, but with opposite directions of causation \citep{bekaert2000,hibbert2008}.
    Conditioning on lagged market variables does not by itself distinguish between these channels.
}

The conditioning variables consist of the previous day's log VIX and five lags each of the normalized return and the daily log VIX change.
I evaluate the impulse response surface at positive and negative return shifts with magnitudes ranging from $0.1s_X$ to $1.5s_X$, where $s_X$ is the sample standard deviation of $X$.\footnote{%
    The grid contains 282 shifts, with magnitudes increasing in increments of $0.01s_X$ for each sign.
    For fixed grid values $d$, inference targets responses and deviations at the realized shifts $s_X d$, with benchmarks evaluated at the same scale.
    The size results assume that the null holds for all scales near the population standard deviation.
    Appendix~\ref{app:kinkproof} justifies this procedure for the kink restriction.}
At the median lagged VIX, a one-standard-deviation shift in $X$ corresponds to a log return shift of 0.86 percentage points.
I estimate both first stages as in Section~\ref{sec:simulations}, forming spline interactions across the twelve regressors.
In every fold, the support criterion excludes all such interactions, leaving the full quadratic polynomial and additive natural cubic splines in the outcome regression.
I use 20 neighbors-left-out folds for estimation and 29{,}999 draws from the dependent multiplier bootstrap with a Bartlett kernel for inference.
Within each bootstrap replication, a common multiplier vector is used across return shifts and horizons to account for dependence among the estimates.\footnote{%
    The Bartlett bandwidth is $\ell_T=\lfloor T^{1/4}\rfloor=9$.
    I omit shifts less than $0.05s_X$ from the benchmark $s_X$ for the linearity test and from either benchmark $\pm s_X$ for the kink test.
    The sign-symmetry test pairs opposite shifts of each magnitude.
    Each test uses a critical value computed over its own grid of shifts and horizons.}

\begingroup
\setlength{\intextsep}{8pt plus 2pt minus 2pt}

Figure~\ref{fig:application-surface} shows the full estimated impulse response surface.
Figure~\ref{fig:application} shows the estimated responses and the additive kink fit relative to the OLS projection at $h=0,1,5,10$.
On impact, the estimates lie above the fitted line at both ends of the grid, especially for positive shifts.
In absolute value, the VIX responds more to losses than to equally large gains.
For shifts of $-1.5s_X$ and $+1.5s_X$, the estimated responses are $8.61$ and $-5.24$ log points on impact and $5.14$ and $-2.61$ after ten trading days.

\begin{figure}[!htb]
\centering
\pdfximage width\linewidth {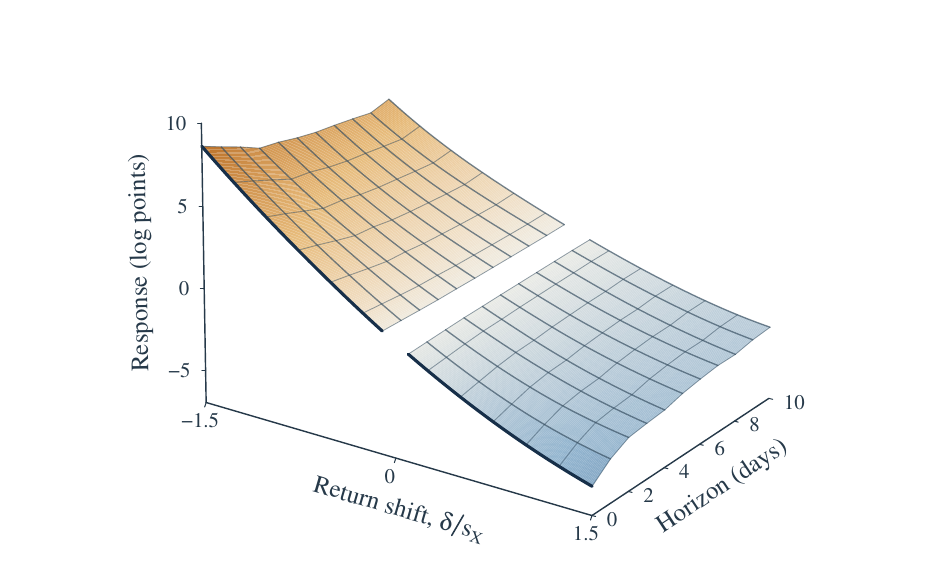}
\pdfrefximage\pdflastximage
\begingroup\singlespacing
\caption{Estimated cumulative log VIX response to shifts in the volatility-normalized S\&P~500 return.}
\label{fig:application-surface}
\endgroup
\end{figure}

\begin{figure}[!htb]
\centering
\pdfximage width.92\linewidth {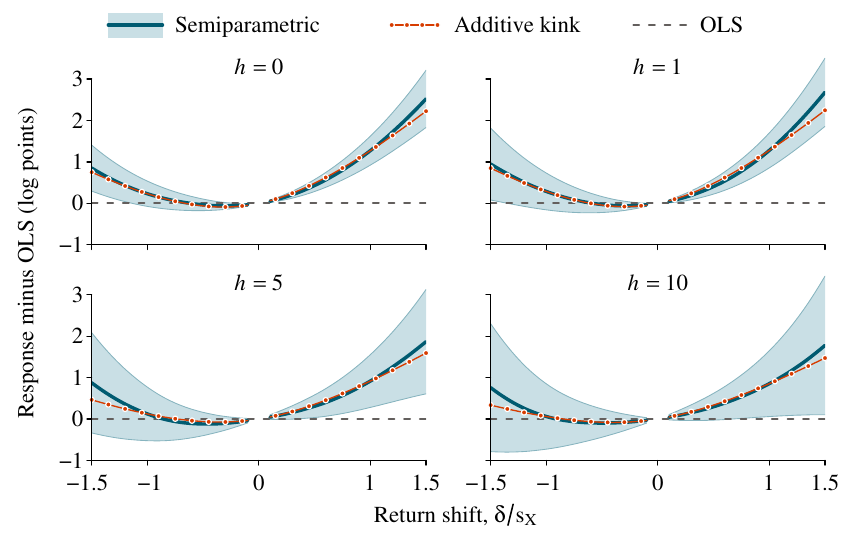}
\pdfrefximage\pdflastximage
\begingroup\singlespacing
\caption{Semiparametric estimates and additive kink fit relative to the OLS response at selected horizons.
    The shaded region represents the simultaneous 95\% confidence band for the semiparametric response, shifted by the OLS response for display.
    It excludes uncertainty in the OLS fit.}
\label{fig:application}
\endgroup
\end{figure}

The joint tests reported in Table~\ref{tab:application} reject all three restrictions, with $p$-values below $0.001$.
The maximum absolute discrepancy between the semiparametric estimates and the linear projection over the grid is 2.68 log points.
For the additive kink, it is only 0.50 log points.
The kink captures much of the nonlinearity with just two return slopes.
The departures from it are nonetheless jointly significant.

\begin{table}[!htbp]
\centering
\begingroup\small\singlespacing
\caption{Joint tests of the return--volatility specifications}\label{tab:application}
\begin{tabular}{lrr}
\hline
Null & Statistic & 95\% critical value \\
\hline
Linearity & 15.36 & 3.04 \\
Sign symmetry & 15.53 & 2.98 \\
Additive kink & 5.44 & 3.20 \\
\hline
\end{tabular}
\par\smallskip
\begin{minipage}{.72\linewidth}\footnotesize\raggedright Each sup-$t$ test covers horizons 0--10 and the tested shifts, using 29{,}999 multiplier draws. All $p$-values are below 0.001.\end{minipage}
\endgroup
\end{table}

Figure~\ref{fig:application-kink} shows where the estimated responses depart significantly from the additive kink.
On impact, the simultaneous band excludes zero at every tested positive shift and at small negative shifts.
Over the next two trading days, significant departures occur only for positive shifts.
At longer horizons, they are confined to large negative shifts between the fifth and ninth trading days.
Pointwise confidence intervals suggest a considerably more widespread pattern of misspecification.
At the ten-day horizon, for example, 46 pointwise intervals exclude zero, whereas the simultaneous band contains zero throughout.

These findings suggest that the additional flexibility needed to describe the return--volatility relationship varies with the forecast horizon. 
At short horizons, the evidence points primarily to departures from the additive kink for positive return shifts. 
At longer horizons, significant departures are confined to large negative shifts.
Allowing for greater flexibility in the response to large losses may therefore be particularly useful for modeling the persistence of increases in implied volatility. 
Relying on pointwise inference alone could lead researchers to introduce additional flexibility at horizons and return magnitudes for which the evidence of misspecification does not survive adjustment for multiple comparisons.

\begin{figure}[!htb]
\centering
\pdfximage width0.75\linewidth {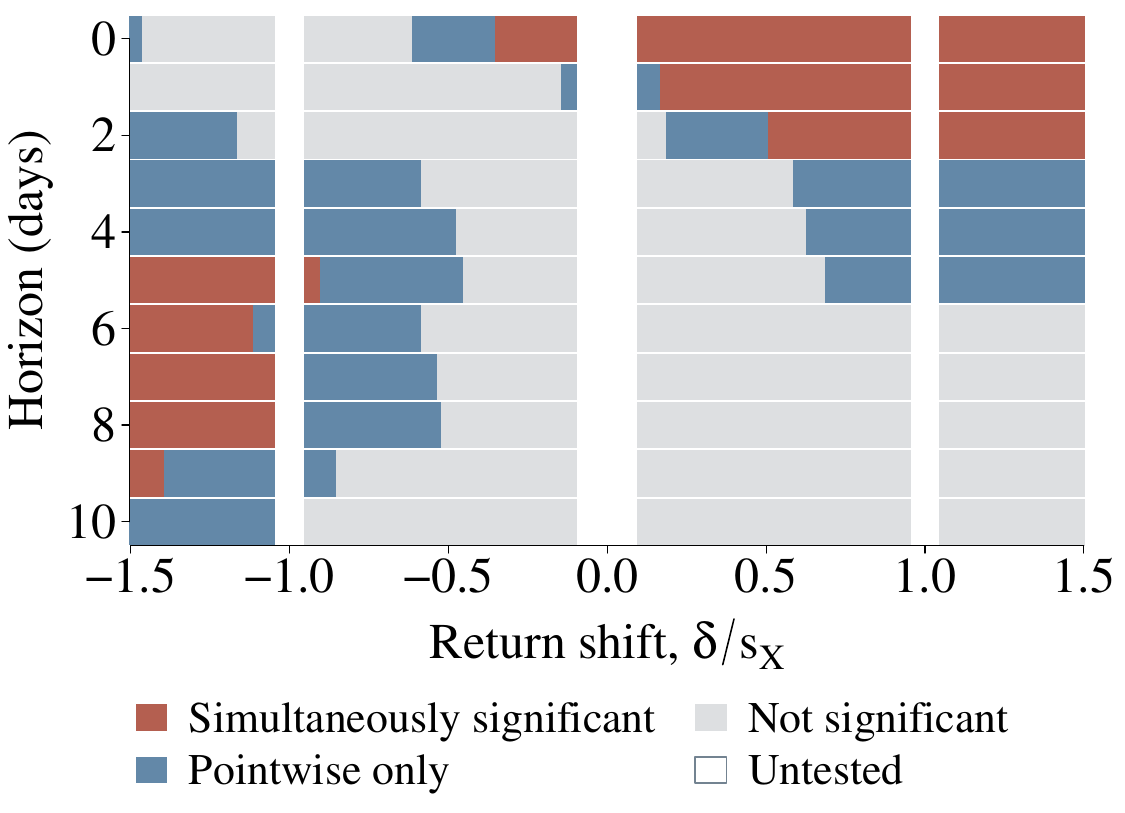}
\makebox[\linewidth][c]{\pdfrefximage\pdflastximage}
\begingroup\singlespacing
\caption{Departures from the additive kink specification across return shifts and horizons.
    Brick red indicates that the simultaneous 95\% confidence band excludes zero.
    Blue indicates that only the pointwise 95\% confidence interval excludes zero.
    Light gray indicates that both contain zero, and white marks untested combinations.}
\label{fig:application-kink}
\endgroup
\end{figure}

\endgroup

\section{Conclusion}\label{sec:conclusion}

Evidence against linearity in the propagation of shocks leaves open the question of how much flexibility is needed to describe the responses to shocks of different sizes and signs.
A nonlinear specification may capture much of the variation in the impulse response surface while imposing restrictions that are at odds with the data at particular shock sizes and horizons.
Identifying these departures requires accounting for the sampling uncertainty associated with examining the entire surface.

In this paper, I develop methods for uniform inference on impulse response surfaces estimated using semiparametric local projections.
I establish a functional Gaussian limit over a continuum of shock sizes and a fixed set of horizons and show that a dependent multiplier bootstrap consistently approximates this limit without refitting the first stages.
The theory accommodates unbounded density ratios and conditional residual moments, allowing for conditionally Gaussian shocked variables and more general forms of conditional heteroskedasticity.
These results yield simultaneous confidence bands for the surface and for deviations from restrictions on its shape, including proportionality and sign symmetry.
In simulations, coverage is close to nominal under linearity and mild nonlinearity and modestly lower under strong nonlinearity.
The power of the joint tests generally increases with the sample size and the degree of nonlinearity.

In the empirical application, I use these methods to assess how much flexibility is needed to model the conditional mean of future implied volatility as a function of the sign and magnitude of daily S\&P 500 returns.
Allowing the conditional mean to have separate, constant slopes for positive and negative returns captures much of the nonlinearity in the estimated impulse response surface.
The joint test nevertheless rejects the restriction implied by this specification.
The simultaneous confidence band reveals a distinct pattern in the departures from the restriction.
At horizons of one and two trading days, significant departures occur only for positive return shifts.
At longer horizons, they occur only for large negative shifts.
Pointwise confidence intervals suggest a considerably more widespread pattern of misspecification.

More generally, the rejection of a parametric specification provides little guidance on how to improve it.
Simultaneous inference on the impulse response surface can identify the shock sizes and horizons at which the data reveal statistically significant departures from a restriction.
This information can help researchers determine where additional flexibility is warranted and where a parsimonious specification may suffice.

\clearpage
\bibliography{source}
\bibliographystyle{apalike}

\appendix
\singlespacing
\numberwithin{equation}{section}
\numberwithin{figure}{section}
\numberwithin{table}{section}

\thispagestyle{empty}
\pdfbookmark[1]{Online Appendix}{online-appendix}
\begin{center}
    \vspace*{0.12\textheight}
    {\LARGE\bfseries Online Appendix\par}
    \medskip
    {\Large \PaperTitle\par}
    \bigskip
    {\large \PaperAuthor\par}
\end{center}

\vspace{4em}
\begingroup
\hypersetup{linkcolor=black}
\newcommand{\AppendixEntry}[1]{%
    \noindent\makebox[2em][l]{\textbf{\ref{#1}}}\nameref{#1}\dotfill\pageref{#1}\par\bigskip}
\AppendixEntry{app:tools}
\AppendixEntry{app:proofs}
\AppendixEntry{app:inference}
\AppendixEntry{app:series}
\endgroup

\clearpage
\pagenumbering{arabic}

\section{Preliminary Lemmas and Sufficient Conditions}\label{app:tools}

This appendix collects the lemmas used to establish the asymptotic results in Appendix~\ref{app:proofs}.
It also provides sufficient conditions for verifying the regularity assumptions on the estimated and true scores.

Throughout this appendix, $C$ denotes a finite constant that may vary from one display to the next.
It may depend on the fixed exponents, the number of horizons, the observation-window lengths, and the mixing constants, but not on the sample size, the weights, or the training input.

\subsection{Covariance and moment inequalities}

To control the contribution of first-stage estimation error uniformly over shock sizes, we require moment bounds for weighted sums of serially dependent random variables.
The following two inequalities are used to establish these bounds in Lemma~\ref{lem:weighted}.

First, \citet[Theorem~1.1(a)]{rio1993} bounds covariance by an integral of upper-tail quantiles.
H\"older's inequality and $\alpha\le\beta$ therefore give, for variables $X,Y$ measurable with respect to sigma-fields whose absolute-regularity coefficient is at most $\beta$,
\begin{equation}\label{eq:covineq}
 |\Cov(X,Y)|\le C_{u,v}\beta^{1-1/u-1/v}\norm{X}_u\norm{Y}_v,
 \qquad u,v>1,\quad 1/u+1/v<1.
\end{equation}
The moment restrictions ensure integrability of the quantile product required by that theorem.

Second, the martingale square-function inequality in \citet[Theorem~3.1, equation~(3.3)]{burkholder1988}, followed by Minkowski's inequality, implies
\begin{equation}\label{eq:burkholder}
 \left\|\sum_{t=1}^n D_t\right\|_s
 \le(s-1)\left\|\Big(\sum_{t=1}^n D_t^2\Big)^{1/2}\right\|_s
 \le(s-1)\Big(\sum_{t=1}^n\norm{D_t}_s^2\Big)^{1/2},\qquad s\ge2,
\end{equation}
for real martingale differences in $L^s$; $s=2$ follows by orthogonality.

\subsection{NLO coupling}

To control first-stage estimation error, it is convenient to treat the fitted nuisance functions as fixed when averaging over the evaluation block.
Serial dependence complicates this argument because the training and evaluation samples may be dependent.
The NLO coupling result of \citet[Lemma~3.1]{semenova2023} allows us to approximate their joint distribution by the product of their marginal distributions.
The following lemma bounds the error of this approximation, accounting for the leads and lags entering each observation window.

Let $\dTV(\mu,\nu)=\sup_A|\mu(A)-\nu(A)|$.

\begin{lemma}[NLO product-law approximation]\label{lem:transfer}
Let $E_k=(W_t:t\in I_k)$ and $g_T=m+1-p-H>0$.
Then
\begin{equation}\label{eq:transfer}
 \dTV(P_{E_k,V_k},P_{E_k}\otimes P_{V_k})\le3\beta_S(g_T).
\end{equation}
For every measurable real statistic $Q(E,V)$ and $x>0$,
\begin{equation}\label{eq:tailtransfer}
 \Prb\{Q(E_k,V_k)>x\}\le\pi_T+3\beta_S(g_T)
   +\sup_{v\in\mathcal V_{k,T}}P_{E_k}\{Q(E_k,v)>x\}.
\end{equation}
The same comparison holds after adjoining any multiplier vector independent of all data and fitting randomness.
\end{lemma}

\begin{proof}[Verification]
For vectors $L,E,R$ depending on primitive times at most $u$, between $v$ and $w$, and at least $z$, respectively, with $u<v\le w<z$, insert the product laws $P_L\otimes P_{ER}$ and $P_L\otimes P_E\otimes P_R$ between $P_{LER}$ and $P_{LR}\otimes P_E$.
The triangle inequality and the definition of absolute regularity give
\[
 \dTV(P_{LER},P_{LR}\otimes P_E)
 \le\beta_S(v-u)+\beta_S(z-w)+\beta_S(z-u).
\]
For fold $k$, the evaluation window occupies primitive times $(k-1)m+1-p$ through $km+H$.
The left training wing ends at $(k-2)m+H$ and the right wing starts at $(k+1)m+1-p$.
Both separating gaps equal $g_T$; the gap between training wings is larger.
Missing boundary wings only reduce the bound.
Tensoring with independent fitting seeds and taking measurable images give \eqref{eq:transfer}; tensoring with independent multipliers preserves it as well.
Applying the comparison to the event $\{Q>x,V_k\in\mathcal V_{k,T}\}$ and integrating over $V_k$ under the product law gives \eqref{eq:tailtransfer}.
\end{proof}

Under the product law, the evaluation block is independent of the training input, while dependence within the evaluation block and between the two training wings is preserved.
The proofs of Theorems~\ref{th:ual} and~\ref{th:feasibleboot} apply \eqref{eq:tailtransfer} separately to each fold and combine the resulting probabilities using a union bound.

\subsection{Moment bounds for weighted sums}

Controlling the empirical process uniformly over shock sizes requires moment bounds for sums of serially dependent random variables.
To accommodate both the original empirical process and its multiplier bootstrap counterpart, we establish these bounds for deterministic and random weights.
An important feature of the latter bound is that it depends only on the marginal moments of the multipliers, allowing for arbitrary dependence among them.

The window process satisfies
\begin{equation}\label{eq:windowmix}
 \beta_W(j)\le1\ (j\le p+H),\qquad
 \beta_W(j)\le\beta_S(j-p-H)\ (j>p+H).
\end{equation}
Hence $B_{s,q}:=\sum_{j\ge1}\beta_W(j)^{1/s-1/q}<\infty$ whenever $2\le s<q$.

The deterministic bound \eqref{eq:detweighted} follows from \citet[Corollary~3]{hansen1991} applied to $c_t\{f(W_t)-Pf\}$.
The proof below uses a martingale-projection decomposition and then conditions on the multiplier vector to obtain \eqref{eq:randweighted}.
For related conditional-expectation bounds and martingale approximations, see \citet{dedecker2003} and \citet{merlevede2006}, respectively.

\begin{lemma}[Weighted moment inequality]\label{lem:weighted}
For $2\le s<q<\infty$, $f\in L^q(P)$, and deterministic real weights $(c_t)_{t=1}^n$,
\begin{equation}\label{eq:detweighted}
 \left\|\sum_{t=1}^n c_t\{f(W_t)-Pf\}\right\|_s
 \le C_{s,q}\Big(\sum_{t=1}^n c_t^2\Big)^{1/2}\norm{f}_q.
\end{equation}
If $(\xi_t)$ is independent of the data and $\sup_t\norm{\xi_t}_s\le M_s$, with arbitrary dependence among its coordinates, then
\begin{equation}\label{eq:randweighted}
 \left\|n^{-1/2}\sum_{t=1}^n\xi_t\{f(W_t)-Pf\}\right\|_s
 \le C_{s,q}M_s\norm{f}_q.
\end{equation}
The second norm integrates data and multipliers.
Both conclusions apply to any contiguous block.
\end{lemma}

\begin{proof}
Let $\cF_i=\sigma(W_u:u\le i)$ and $\mathcal P_iX=\E[X\mid\cF_i]-\E[X\mid\cF_{i-1}]$.
For $s'=s/(s-1)$, equation~\eqref{eq:covineq} with exponents $(q,s')$ and $L^s$ duality give
\[
 \norm{\E[f(W_t)-Pf\mid\cF_{t-j}]}_s
 \le C\beta_W(j)^{1/s-1/q}\norm{f}_q,\qquad j\ge1.
\]
Thus $\norm{\mathcal P_tf(W_t)}_s\le2\norm{f}_q$ and, for $j\ge1$,
\[
 \norm{\mathcal P_{t-j}f(W_t)}_s
 \le C\{\beta_W(j)^{1/s-1/q}+\beta_W(j+1)^{1/s-1/q}\}\norm{f}_q.
\]
The coefficients are summable, and telescoping conditional expectations yields
\[
 f(W_t)-Pf=\sum_{j\ge0}\mathcal P_{t-j}f(W_t)\quad\text{in }L^s.
\]
For each $j$, $(c_t\mathcal P_{t-j}f(W_t))_t$ is a martingale-difference sequence with filtration $(\cF_{t-j})_t$.
Apply \eqref{eq:burkholder}, then sum the displayed projection bounds over $j$ by Minkowski.
This proves \eqref{eq:detweighted} with a constant depending only on $s,q,B_{s,q}$.
For random weights, condition on their vector and integrate \eqref{eq:detweighted}.
Minkowski in $L^{s/2}$ gives
\[
 \left\|\Big(n^{-1}\sum_{t=1}^n\xi_t^2\Big)^{1/2}\right\|_s
 \le\sup_t\norm{\xi_t}_s.
\]
This proves \eqref{eq:randweighted}.
Stationarity gives the block version.
\end{proof}

\subsection{Localized chaining and interpolation}

Lemma~\ref{lem:weighted} provides moment bounds at any fixed shock size.
Extending these bounds uniformly over $\Delta$ requires controlling how rapidly the empirical process varies with the size of the shock.
The following two lemmas exploit this regularity for complementary purposes.
Lemma~\ref{lem:chaining} bounds the supremum of the empirical process over $\Delta$, while Lemma~\ref{lem:interp} bounds the error from approximating a continuous process by linear interpolation over a finite grid.

For multipliers independent of the data as in Lemma~\ref{lem:weighted}, put $\G_n^\xi f=n^{-1/2}\sum_t\xi_t\{f(W_t)-Pf\}$.
The choice $\xi_t\equiv1$ gives the ordinary centered empirical process.

Both bounds follow from \citet[Corollary~2.2.5]{vandervaart1996} with the polynomial Orlicz function $x\mapsto x^s$, using Lemma~\ref{lem:weighted} for the empirical-process increment bound.
Direct proofs are included for completeness.

\begin{lemma}[Localized curve bound]\label{lem:chaining}
Suppose $(f_\delta:\delta\in\Delta)$ has jointly measurable evaluations and continuous paths outside a common null set, and
\[
 \sup_\delta\norm{f_\delta}_q\le r,\qquad
 \norm{f_\delta-f_{\delta'}}_q\le L|\delta-\delta'|^\kappa,
 \qquad\kappa>1/s.
\]
Then, uniformly in $n$,
\begin{equation}\label{eq:localized}
 \left\|\sup_{\delta\in\Delta}|\G_n^\xi f_\delta|\right\|_s
 \le CM_s\{r+D^{1/s}r^{1-1/(s\kappa)}L^{1/(s\kappa)}\}.
\end{equation}
\end{lemma}

\begin{proof}
Begin with $N+1$ equally spaced points in $\Delta$ and refine dyadically.
By \eqref{eq:randweighted} and $\norm{\max_{i\le M}|X_i|}_s\le(\sum_i\norm{X_i}_s^s)^{1/s}$, the coarse-grid maximum is at most $CM_sr(N+1)^{1/s}$.
At refinement $j\ge1$, there are $N2^{j-1}$ new points at distance $D/(N2^j)$ from their parents.
Their maximum increment has $L^s$ norm at most
\[
 CM_sLD^\kappa N^{1/s-\kappa}2^{-j(\kappa-1/s)}.
\]
Summing over $j$ is valid because $s\kappa>1$.
Continuity of sample paths and of $Pf_\delta$ identifies the interval supremum with the dense-grid supremum.
Thus the bound is $CM_s\{r(N+1)^{1/s}+LD^\kappa N^{1/s-\kappa}\}$.
For $r,L>0$, take $N=\max\{1,\lceil D(L/r)^{1/\kappa}\rceil\}$ to obtain \eqref{eq:localized}.
If $L=0$, use the scalar bound.
If $r=0$, continuity and a countable dense grid make the process identically zero almost surely.
\end{proof}

\begin{lemma}[Interpolation bound]\label{lem:interp}
Let $X\in\cC$ be a continuous process satisfying $\max_h\norm{X_h(\delta)-X_h(\delta')}_s\le L|\delta-\delta'|^\kappa$ with $s\kappa>1$.
Let $Q_J=\{\delta_-+iD2^{-J}:i=0,\ldots,2^J\}$ and let $\Pi_J$ be piecewise-linear interpolation from this grid, whose mesh is $d_J=D2^{-J}$.
Then
\begin{equation}\label{eq:interp}
 \big\|\norm{X-\Pi_JX}_\infty\big\|_s
 \le C L D^{1/s}d_J^{\kappa-1/s}.
\end{equation}
\end{lemma}

\begin{proof}
Refine every grid cell dyadically.
At refinement $j\ge1$, the change in the linear interpolant is largest at a new midpoint; its value there is the midpoint value minus the average of the two endpoint values.
Its $L^s$ norm is bounded by $L(d_J2^{-j})^\kappa$.
There are $(H+1)2^{J+j-1}$ such points.
The finite-maximum inequality and summation over $j$ give \eqref{eq:interp}.
Path continuity makes the refined interpolants converge uniformly to $X$.
\end{proof}

Lemma~\ref{lem:chaining} is used to establish the uniform negligibility of first-stage estimation error in the proofs of Theorems~\ref{th:ual} and~\ref{th:feasibleboot}.
Lemma~\ref{lem:interp} allows the bootstrap convergence results established on finite grids to be extended to the entire impulse response surface.

\subsection{Sufficient conditions for score bounds}\label{app:primitive}

The bound in Lemma~\ref{lem:chaining} depends on both the magnitude of the score errors and their regularity in the size of the shock.
This subsection provides sufficient conditions for verifying the corresponding requirements in Assumptions~\ref{as:nuis} and~\ref{as:product}(a) in terms of the underlying nuisance functions and their estimation errors.
It also provides analogous conditions for the true scores in Assumption~\ref{as:oracle}.

These conditions accommodate a variety of first-stage estimators.
The bounds on estimation errors hold for deterministic admissible training inputs, uniformly across folds and horizons.

\subsubsection{Bounds on the magnitude of score errors}
The shift identity gives $\norm{d_h(X+\delta,Z)}_q^q=P[r_\delta(U)|d_h(U)|^q]$, which proves \eqref{eq:weightedA}.
Conditional integration gives \eqref{eq:weightedB}.
Under the centered-product alternative, H\"older's inequality gives the sufficient radius $(\sup_\delta\norm{b_\delta}_{2q})(\max_h\norm{d_h}_{2q})$.

\subsubsection{Regularity of score errors in shock size.}
For Lipschitz curves, taking $s=2$ and $\kappa=1$ reduces \eqref{eq:rates} to
\begin{equation}\label{eq:lipschitz}
 r_{j,T}\to0,\qquad r_{j,T}L_{j,T}\to0.
\end{equation}
Thus bounded Lipschitz constants require only consistency for the centered terms.
Derivative consistency is not required, and increasing Lipschitz constants are allowed when the estimation error shrinks sufficiently quickly.
The root-$T$ product requirement remains separate.
These conditions control complexity in the shift index; they do not require an entropy bound over the entire collection of nuisance functions a learning algorithm might produce.

For Lipschitz moduli, suppose $x\mapsto d_h(x,z)$ and $\delta\mapsto r_\delta(u),b_\delta(u)$ are absolutely continuous on the relevant intervals, with jointly measurable derivatives.
Sufficient constants are
\begin{align}
 L_{A,T}&\ge\sup_{h,\delta}
 \{\norm{r_\delta^{1/q}\partial_x d_h}_q+
   \norm{(\partial_\delta r_\delta)d_h}_q\},\label{eq:derA}\\
 L_{B,T}&\ge\sup_{h,\delta}\norm{w_{h,q}\partial_\delta b_\delta}_q,\label{eq:derB}\\
 L_{C,T}&\ge\sup_{h,\delta}\norm{(\partial_\delta b_\delta)d_h}_q
 \quad\text{under Assumption~\ref{as:product}(a).}\label{eq:derC}
\end{align}
Suprema may be essential suprema when derivatives exist only almost everywhere.
Integrating derivatives and applying Minkowski proves \eqref{eq:moduli} with $\kappa=1$; the shifted derivative norm is handled by \eqref{eq:shift}.
These bounds do not have to converge to zero, instead their products with the corresponding radii must satisfy \eqref{eq:lipschitz}.

\subsubsection{Regularity of true scores in shock size}
Similarly, for absolutely continuous oracle paths, if
\[
 J_g=\sup_{h,\delta}\norm{r_\delta^{1/q_0}\partial_xg_{0,h}}_{q_0}<\infty,
 \qquad
 J_r=\sup_{h,\delta}\norm{w_{h,q_0}\partial_\delta r_\delta}_{q_0}<\infty,
\]
then Fubini and the shift identity give $\theta_h'(\delta)=P\partial_xg_{0,h}(X+\delta,Z)$ almost everywhere and
\[
 \partial_\delta\psi_{h,\delta}
 =\partial_xg_{0,h}(X+\delta,Z)+(\partial_\delta r_\delta)e_h-\theta_h'(\delta).
\]
Minkowski yields $L_0\le2J_g+J_r$ for the oracle Lipschitz modulus.
A finite $L^{q_0}$ norm at one shift supplies the uniform radius.
If zero belongs to $\Delta$, $\psi_{h,0}=0$ provides that anchor.
These are conditions at the truth, distinct from the nuisance-error bounds.

\clearpage
\section{Proofs of the Asymptotic Results}\label{app:proofs}

The proofs proceed by separating the contribution of first-stage estimation error from the sampling variation of the true scores.
Appendix~\ref{app:ual} establishes that the former is asymptotically negligible uniformly over shock sizes and horizons.
Appendix~\ref{app:dmr} establishes the functional Gaussian limit for the oracle process and extends it to the estimated impulse response surface.

The bootstrap argument follows a similar strategy.
Appendix~\ref{app:oracleboot} establishes the validity of the dependent multiplier bootstrap based on the true scores.
Appendix~\ref{app:replacement} then shows that replacing the true scores with their estimated counterparts preserves bootstrap validity under the same first-stage conditions.

\subsection{Proof of Theorem~\ref{th:ual}}\label{app:ual}
For each fixed admissible training input, Lemma~\ref{lem:chaining} bounds the centered empirical process in terms of
\begin{equation}\label{eq:rho}
 \rho_{j,T}=r_{j,T}
 +D^{1/s}r_{j,T}^{1-1/(s\kappa)}L_{j,T}^{1/(s\kappa)}.
\end{equation}

Let $\G_k f=m^{-1/2}\sum_{t\in I_k}\{f(W_t)-Pf\}$.
On the intersection of the admissible training events, \eqref{eq:decomp}--\eqref{eq:means} give the exact identity
\begin{equation}\label{eq:exactR}
 \begin{split}
 R_T&:=\sqrt T(\thhat-\theta)-Z_T\\
 &=\sum_{k=1}^K\sqrt{m/T}\,\G_k(A_k+B_k-C_k)
   -\sqrt T\sum_{k=1}^K(m/T)PC_k.
 \end{split}
\end{equation}
Population-centered expressions may be assigned arbitrary values off these events; the estimator and fitted evaluations remain defined there.

Under Assumption~\ref{as:product}(a), Lemma~\ref{lem:chaining} with weights one gives, for every deterministic admissible input and $j=A,B,C$,
\[
 \left\|\max_h\sup_\delta|\G_kF_{j,k,h,\delta}|\right\|_s\le C\rho_{j,T}.
\]
By \eqref{eq:rates}, $\rho_{j,T}\to0$.
Markov's inequality under the marginal evaluation-block law and Lemma~\ref{lem:transfer} imply negligibility for the actual fitted inputs.
More explicitly, transferring the union of component exceedances once per fold yields, for fixed $\varepsilon>0$ and sufficiently large $T$,
\begin{equation}\label{eq:ualtail}
 \Prb\{\norm{R_T}_\infty>\sqrt T b_T+\varepsilon\}
 \le K\pi_T+3K\beta_S(g_T)+C\varepsilon^{-s}\sum_{j=A,B,C}\rho_{j,T}^s.
\end{equation}
Here $K$ and $H$ are fixed.
The right side vanishes, and $\sqrt T b_T\to0$.

Under Assumption~\ref{as:product}(b), handle $A,B$ as above and leave the product term uncentered.
For every deterministic admissible input, stationarity gives
\[
 \E_{E_k}\left[\max_h\sup_\delta
 \left|m^{-1/2}\sum_{t\in I_k}C_{k,h,\delta}(W_t)\right|\right]
 \le\sqrt m\,e_T.
\]
Markov's inequality, the same NLO transfer, and summation over the fixed number of folds bound the product contribution by a vanishing term because $\sqrt T e_T\to0$.
The analogue of the last term in \eqref{eq:ualtail} is $C\varepsilon^{-s}(\rho_{A,T}^s+\rho_{B,T}^s)+C\varepsilon^{-1}\sqrt T e_T$.
This proves \eqref{eq:ual} under either alternative.\hfill$\square$

\subsection{Proof of Theorem~\ref{th:fclt}}\label{app:dmr}

\subsubsection{Application of the bracketing theorem}
By \citet[Theorem~1]{doukhan1995}, a stationary absolutely regular empirical process indexed by a class $\cF\subset L^{2,\beta}(P)$ has a tight Gaussian limit with its long-run covariance when $\sum_j\beta(j)<\infty$ and
\begin{equation}\label{eq:DMRentropy}
 \int_0^1\sqrt{\log N_{[]}(\varepsilon,\cF,\norm{\cdot}_{2,\beta})}\,d\varepsilon<\infty.
\end{equation}
The result supplies sample paths uniformly continuous in the relevant dependence-adjusted metric.
The oracle score class satisfies these hypotheses, as shown below.

Apply the theorem to the primitive window $\Xi_t=(S_{t-p},\ldots,S_{t+H})$ and view $\psi_a$ as its composition with $W$.
A standard Borel state space admits a compatible Polish realization.
An independent uniform variable can be adjoined to the probability space if needed for the convention in the theorem, without altering the data law.
The mixing bound \eqref{eq:windowmix} applies to $\Xi_t$ as well.

For the upper-tail quantile $Q_f(u)=\inf\{x\ge0:P(|f|>x)\le u\}$, set $\beta_\Xi(0)=1$, $\beta(t)=\beta_\Xi(\lfloor t\rfloor)$, and
\[
 \norm{f}_{2,\beta}^2=\int_0^1\beta^{-1}(u)Q_f(u)^2\,du,
 \qquad \beta^{-1}(u)=\inf\{t\ge0:\beta(t)\le u\}.
\]
Geometric mixing gives $\beta^{-1}(u)\le C\{1+\log(1/u)\}$; Markov's inequality gives $Q_f(u)\le\norm{f}_{q_0}u^{-1/q_0}$.
Hence
\begin{equation}\label{eq:DMRnorm}
 \norm{f}_{2,\beta}^2
 \le C\norm{f}_{q_0}^2\int_0^1\{1+\log(1/u)\}u^{-2/q_0}\,du
 \le C\norm{f}_{q_0}^2.
\end{equation}
The integral is finite because $q_0>2$.

Let $\cF_0=\{\psi_{h,\delta}:h\in\cH,\delta\in\Delta\}$.
For a subinterval $I=[a,a+d]\subset\Delta$, define $E_{h,I}(w)=\sup_{\delta\in I}|\psi_{h,\delta}(w)-\psi_{h,a}(w)|$.
Common path continuity makes this a measurable supremum.
On a dyadic refinement of $I$, the finite-maximum inequality in $L^{q_0}$ and \eqref{eq:oracle} give
\begin{equation}\label{eq:bracketenv}
 \norm{E_{h,I}}_{q_0}
 \le C L_0d^{\kappa_0}\sum_{j\ge0}2^{-j(\kappa_0-1/q_0)}
 \le C L_0d^{\kappa_0}.
\end{equation}
The sum converges because $q_0\kappa_0>s_0\kappa_0>1$.
Thus $[\psi_{h,a}-E_{h,I},\psi_{h,a}+E_{h,I}]$ is a pointwise bracket, after setting versions to zero on their common null set.
Its dependence-adjusted width is at most $CL_0d^{\kappa_0}$ by \eqref{eq:DMRnorm}.
Partitioning $\Delta$ yields
\begin{equation}\label{eq:brackets}
 N_{[]}(\varepsilon,\cF_0,\norm{\cdot}_{2,\beta})
 \le C(H+1)\{1+D(L_0/\varepsilon)^{1/\kappa_0}\}.
\end{equation}
If $L_0=0$, the class is finite after common-version identification.
Equation~\eqref{eq:brackets} proves \eqref{eq:DMRentropy}; taking $I=\Delta$ in \eqref{eq:bracketenv} also supplies an $L^{q_0}$ envelope.
Stationarity, mixing summability, class membership, and countable separability are therefore verified.

The theorem gives the oracle functional Gaussian limit.
The bound $\norm{\psi_{h,\delta}-\psi_{h,\delta'}}_{2,\beta}\le C|\delta-\delta'|^{\kappa_0}$ identifies a version continuous in $\delta$.
The processes can accordingly be regarded as Borel elements of the separable space $\cC$; the convergence is \eqref{eq:oracleclt}.

\subsubsection{Covariance and passage to the feasible process}
For $j\ne0$, equation~\eqref{eq:covineq} and \eqref{eq:oracle} imply
\[
 \sup_{a,b}|\Cov\{\psi_a(W_0),\psi_b(W_j)\}|
 \le C M_0^2\beta_W(|j|)^{1-2/q_0}.
\]
At $j=0$, use Cauchy--Schwarz.
The resulting summable bound proves uniform absolute convergence in \eqref{eq:Gamma}.
It also gives
\begin{equation}\label{eq:lrbound}
 |\Gamma(f,g)|\le C\norm{f}_{q_0}\norm{g}_{q_0},
\end{equation}
for the centered functions used here, so the kernel is continuous on each pair of horizon components and has the stated cross-horizon covariance.

For completeness, the feasible centered processes are well defined as elements of $\cC$ even on inadmissible training events.
Put $Q_{t,a}=\mhat_{t,a}-m_a(W_t;g_0,\alpha_0)$ and let bars denote common-sample means.
The pointwise identity \eqref{eq:decomp}, valid for all finite fitted evaluations, yields
\begin{equation}\label{eq:actualprocesses}
 \sqrt T(\thhat_a-\theta_a)=T^{-1/2}\sum_t\{\psi_a(W_t)+Q_{t,a}\},
 \quad
 \psihat_{t,a}=\psi_a(W_t)-\bar\psi_a+Q_{t,a}-\bar Q_a.
\end{equation}
Assumptions~\ref{as:versions} and \ref{as:oracle} give continuity and joint measurability of these expressions without using off-event population expectations.
Theorem~\ref{th:ual} and Slutsky's theorem now establish \eqref{eq:feasibleclt}.\hfill$\square$

\subsection{Oracle multiplier law and covariance}\label{app:oracleboot}
Define the oracle counterpart of \eqref{eq:bootprocesses}, built from the true scores,
\begin{equation}\label{eq:oraclebootprocess}
 Z_T^*(a)=\frac1{\sqrt T}\sum_{t=1}^T\xi_{t,T}\psi_a(W_t).
\end{equation}
Given $\mathcal D_T$, this process is centered Gaussian with covariance kernel
\begin{equation}\label{eq:oraclecov}
 \Ghat_T^o(a,b)=\frac1T\sum_{t,t'=1}^T \omega_{\ell_T}(t-t')\,
                         \psi_a(W_t)\psi_b(W_{t'}).
\end{equation}

\begin{lemma}[Oracle multiplier law and covariance]\label{lem:oracleboot}
Under the framework of Section~\ref{sec:setup}, suppose Assumption~\ref{as:oracle} holds with $q_0>4$ and $\ell_T$ satisfies \eqref{eq:bandwidth}.
Then, for the limit $Z$ of Theorem~\ref{th:fclt},
\begin{equation}\label{eq:oraclebootresult}
 \dBL\{\cL^*(Z_T^*),\cL(Z)\}\pto0,
 \qquad
 \sup_{a,b\in\cA}|\Ghat_T^o(a,b)-\Gamma(a,b)|\pto0.
\end{equation}
\end{lemma}

For the unbounded H\"older score class in \eqref{eq:psi}, I adapt the argument of \citet{doukhan2015}, who use convergence of the conditional covariance and Gaussianity to establish finite-dimensional convergence.
Both \citet{doukhan2015} and \citet{bucher2016} establish equicontinuity for empirical distribution processes.
For these scores, I use the moments in Assumption~\ref{as:oracle} and the mixing of $(S_t)$ to bound covariances of lag products.
Lemmas~\ref{lem:weighted}--\ref{lem:interp} bound the interpolation error, giving uniform covariance consistency and extending conditional Gaussian convergence on fixed grids to the full surface.

\subsubsection{Covariance estimation at fixed coordinates}
Let $\gamma_{ab}(j)=\E[\psi_a(W_0)\psi_b(W_j)]$.
For $0\le j<T$, define
\[
 \widehat\gamma_{T,ab}(j)=T^{-1}\sum_{t=1}^{T-j}\psi_a(W_t)\psi_b(W_{t+j}).
\]
The lag-product process has $L^{q_0/2}$ norm at most $M_0^2$ and primitive window length $j+p+H+1$.
For separations $v>j+p+H$, its covariance is bounded using \eqref{eq:covineq} by $CM_0^4\beta_S(v-j-p-H)^{1-4/q_0}$.
For smaller separations Cauchy--Schwarz gives a constant bound.
Since $q_0>4$, these estimates imply, uniformly in $a,b,j$,
\begin{equation}\label{eq:lagvariance}
 \Var\{\widehat\gamma_{T,ab}(j)\}\le C(j+1)/T.
\end{equation}

Express \eqref{eq:oraclecov} as the zero-lag estimate plus the Bartlett-weighted positive-lag estimates in both directions.
Minkowski and \eqref{eq:lagvariance} give
\begin{equation}\label{eq:covrate}
 \norm{\Ghat_T^o(a,b)-\E\Ghat_T^o(a,b)}_2
 \le\frac C{\sqrt T}\left(1+\sum_{j=1}^{\ell_T-1}\sqrt{j+1}\right)
 \le C\ell_T^{3/2}/\sqrt T=o(1).
\end{equation}
Also $\E\widehat\gamma_{T,ab}(j)=(1-j/T)\gamma_{ab}(j)$.
The uniform summable covariance bound from Appendix~\ref{app:dmr} handles the Bartlett taper, lag truncation, and sample edges, giving $\sup_{a,b}|\E\Ghat_T^o(a,b)-\Gamma(a,b)|\to0$.
The covariance estimator is thus consistent at each fixed pair of coordinates.
Uniform consistency follows from the interpolation argument below.

\subsubsection{Uniform covariance and conditional functional convergence}
Every $\xi_{t,T}$ is marginally standard normal.
Lemmas~\ref{lem:weighted}--\ref{lem:interp}, with the oracle exponents, yield
\begin{equation}\label{eq:bootmoments}
 \sup_T\big\|\norm{Z_T^*}_\infty\big\|_{s_0}<\infty,
 \qquad
 \big\|\norm{Z_T^*-\Pi_J Z_T^*}_\infty\big\|_{s_0}
 \le C d_J^{\kappa_0-1/s_0}.
\end{equation}
These norms integrate both data and multiplier randomness.
Define
\[
 \Ghat_{T,J}^o(a,b)=\E^*[(\Pi_J Z_T^*)(a)(\Pi_J Z_T^*)(b)].
\]
Since $s_0\ge2$ and interpolation contracts the supremum norm, Cauchy--Schwarz under the joint law gives
\begin{equation}\label{eq:covinterp}
 \E\norm{\Ghat_T^o-\Ghat_{T,J}^o}_\infty
 \le2\big\|\norm{Z_T^*-\Pi_JZ_T^*}_\infty\big\|_2
       \big\|\norm{Z_T^*}_\infty\big\|_2
 \le C d_J^{\kappa_0-1/s_0}.
\end{equation}
Here the covariance norm is over $\cA\times\cA$.
For fixed $J$, the interpolated kernel is a convex bilinear interpolation of a finite covariance matrix.
Its difference from the analogous interpolation $\Gamma_J$ of $\Gamma$ is bounded by the largest error among those finitely many entries, which tends to zero in probability.
Uniform continuity gives $\norm{\Gamma_J-\Gamma}_\infty\to0$.
Markov's inequality applied to \eqref{eq:covinterp}, first taking $T\to\infty$ and then $J\to\infty$, proves uniform oracle covariance consistency.

On each fixed grid, $Z_T^*$ is exactly Gaussian conditional on the data.
Convergence of its covariance matrix gives conditional weak convergence to the corresponding Gaussian grid vector of $Z$, including when that matrix is singular.
Let $d_{\mathrm{BL},J}$ use the maximum norm on grid vectors.
Linear interpolation is a contraction, so
\begin{equation}\label{eq:BLgrid}
 \begin{split}
 \dBL\{\cL^*(Z_T^*),\cL(Z)\}
 \le{}&\E^*[2\wedge\norm{Z_T^*-\Pi_JZ_T^*}_\infty]\\
 &+d_{\mathrm{BL},J}\{\cL^*(Z_T^*|_{Q_J}),\cL(Z|_{Q_J})\}\\
 &+\E[2\wedge\norm{Z-\Pi_JZ}_\infty].
 \end{split}
\end{equation}
For fixed $J$, the middle term tends to zero in probability.
The first is uniformly small in probability as $J\to\infty$, by \eqref{eq:bootmoments} and Markov's inequality.
The last tends to zero by continuity of $Z$ on a compact interval and bounded convergence.
This proves conditional functional convergence.\hfill$\square$

\subsection{Proof of Theorem~\ref{th:feasibleboot}}\label{app:replacement}
Under independent sampling, \citet{kennedy2019} obtains multiplier bands for the incremental-intervention curve using the same first-stage fits and rates as for its Gaussian limit.
Here the NLO product-law approximation permits the replacement of oracle scores by fitted scores under a common vector of dependent multipliers.
Appendix~\ref{app:replacement:centering} establishes
\begin{equation}\label{eq:replacementmain}
 \norm{\widehat Z_T^*-Z_T^*}_\infty=\op(1)
\end{equation}
under the joint data--multiplier law and conditionally in probability.
Lemma~\ref{lem:weighted} uses only marginal multiplier moments, so the radius--modulus bounds \eqref{eq:rho} acquire no bandwidth factor.
The same first-stage conditions suffice under either product-remainder alternative in Assumption~\ref{as:product}, including the product-envelope bound.
Conditional Gaussianity then allows uniform covariance consistency to be established from the conditional negligibility of the replacement error.

\subsubsection{Replacement under the original nuisance rates}

The replacement assertion is first established for any multiplier vector independent of the full data and fitting randomness, with uniformly bounded marginal $L^s$ norms.
Let
\[
 U_T^*=T^{-1/2}\sum_{t=1}^T\xi_{t,T}
 \{\mhat_{t,\cdot}-m_{\cdot}(W_t;g_0,\alpha_0)\}.
\]
Under the assumptions of Theorem~\ref{th:ual},
\begin{equation}\label{eq:rawreplacement}
 \norm{U_T^*}_\infty=\op(1).
\end{equation}
To establish this, tensor the NLO comparison in Lemma~\ref{lem:transfer} with the law of the full multiplier vector.
Under the resulting product law, hold the training input fixed.
The fitted-score difference is exactly $A+B-C$.

For $A,B$, and centered $C$ under Assumption~\ref{as:product}(a), Lemma~\ref{lem:chaining} bounds the blockwise multiplier supremum by $C\rho_{j,T}$ in $L^s$.
Markov's inequality, NLO transfer, and fixed $K,H$ make their contributions $\op(1)$ under the actual joint law.
The remaining population term in alternative~(a) is bounded on admissible events by
\[
 \frac{b_T}{\sqrt T}\sum_{t=1}^T|\xi_{t,T}|,
\]
whose multiplier expectation is at most $\sqrt T b_T\sup_t\E|\xi_{t,T}|=o(1)$.

Under alternative~(b), set $F_{k,T}(W)=\sup_\delta|b_{k,\delta}(U)|\max_h|d_{k,h}(U)|$.
Stationarity gives $\E_{E_k}[m^{-1/2}\sum_{t\in I_k}F_{k,T}(W_t)]\le\sqrt m e_T$ for every admissible input.
The same transfer and Markov argument as in Appendix~\ref{app:ual} implies
\[
 Q_T:=T^{-1/2}\sum_{t=1}^T\sup_{h,\delta}|C_{k(t),h,\delta}(W_t)|=\op(1).
\]
Conditional on the data, the expected supremum of the multiplier-weighted product is at most $(\sup_t\E|\xi_{t,T}|)Q_T=\op(1)$.
Thus no second moment of this product is needed, and \eqref{eq:rawreplacement} holds under both alternatives.

If $R_T^*=\norm{U_T^*}_\infty$, then $\E[\Prb^*(R_T^*>\varepsilon)]=\Prb(R_T^*>\varepsilon)\to0$.
Markov's inequality yields conditional negligibility in probability.
Likewise,
\begin{equation}\label{eq:truncated}
 \E^*[2\wedge R_T^*]\pto0,
\end{equation}
because its unconditional expectation tends to zero.

\subsubsection{Centering and conditional law}\label{app:replacement:centering}
Return to the Gaussian moving-average construction.
Theorems~\ref{th:ual} and \ref{th:fclt} give $\sqrt T\norm{\thhat-\theta}_\infty=\Op(1)$.
Subtracting \eqref{eq:oraclebootprocess} from \eqref{eq:bootprocesses} yields
\begin{equation}\label{eq:center}
 \widehat Z_T^*(a)-Z_T^*(a)
 =U_T^*(a)-(\thhat_a-\theta_a)S_T^*,
 \qquad S_T^*=T^{-1/2}\sum_{t=1}^T\xi_{t,T}.
\end{equation}
The Bartlett kernel gives $\E^*[(S_T^*)^2]\le\sum_j\omega_{\ell_T}(j)=\ell_T$.
Consequently the conditional expected supremum of the centering term is at most
\[
 \sqrt{\ell_T}\norm{\thhat-\theta}_\infty
 =\Op(\sqrt{\ell_T/T})=\op(1).
\]
Combining this with \eqref{eq:rawreplacement}--\eqref{eq:truncated} proves \eqref{eq:replacementmain} jointly and conditionally in probability, and
\[
 \E^*[2\wedge\norm{\widehat Z_T^*-Z_T^*}_\infty]\pto0.
\]
The latter bounds the bounded-Lipschitz distance between the feasible and oracle conditional laws.
Lemma~\ref{lem:oracleboot} and the triangle inequality give the first conclusion of Theorem~\ref{th:feasibleboot}.

\subsubsection{Uniform covariance consistency}
Let $D_T^*=\widehat Z_T^*-Z_T^*$ and put
\[
 V_{D,T}=\sup_a\E^*[D_T^*(a)^2],\qquad
 V_{O,T}=\sup_a\Ghat_T^o(a,a)=\Op(1).
\]
The difference process is centered Gaussian conditional on $\mathcal D_T$.
For $\varepsilon>0$,
\begin{equation}\label{eq:gaussiantail}
 \Prb^*(\norm{D_T^*}_\infty>\varepsilon)
 \ge\sup_a\Prb^*(|D_T^*(a)|>\varepsilon)
 =2\Phi(-\varepsilon/\sqrt{V_{D,T}}),
\end{equation}
with value zero on the right when $V_{D,T}=0$.
The normal tail probability is a continuous nondecreasing function of the variance, so its supremum is the tail probability evaluated at $V_{D,T}$.
Conditional negligibility implies $V_{D,T}\pto0$: on $\{V_{D,T}\ge v\}$, the right side is bounded below by a positive constant for each $v>0$.
Conditional Cauchy--Schwarz now gives
\[
 \norm{\Ghat_T^f-\Ghat_T^o}_\infty
 \le2\sqrt{V_{D,T}V_{O,T}}+V_{D,T}=\op(1).
\]
Combine with Lemma~\ref{lem:oracleboot} to prove the second conclusion.\hfill$\square$

\newpage
\section{Proofs of the Inference Results}\label{app:inference}

This appendix establishes the validity of the simultaneous confidence bands and joint tests developed in Section~\ref{sec:inference}.
Appendices~\ref{app:studentization} and~\ref{app:simultaneous} derive the limiting distribution of the studentized supremum and the resulting coverage and testing properties.
Appendix~\ref{app:kinkproof} extends the argument to the kink restriction, accounting for the estimation of population moments.
Appendix~\ref{app:inference-grid} justifies the numerical implementation.

\subsection{Studentization and the limiting supremum}\label{app:studentization}

Fix a law satisfying the assumptions of Theorem~\ref{th:feasibleboot} and Assumption~\ref{as:restriction}, and define
\begin{align}
 X_{\mathcal R,T}(b)
 &=\frac{\sqrt T\{\mathcal R(\thhat-\theta)\}(b)}
          {\widehat\sigma_{\mathcal R,T}(b)},\label{eq:studentized-process}\\
 X_{\mathcal R,T}^*(b)
 &=\frac{(\mathcal R\widehat Z_T^*)(b)}
          {\widehat\sigma_{\mathcal R,T}(b)},
 \qquad
 X_{\mathcal R}(b)=\frac{(\mathcal RZ)(b)}{\sigma_{\mathcal R}(b)}.\notag
\end{align}

By \eqref{eq:contrastscores}--\eqref{eq:contrastcovhat}, $\Ghat_T^{\mathcal R}$ is given by \eqref{eq:contrastcov} with $\Ghat_T^f$ in place of $\Gamma$.
Hence \eqref{eq:restriction-map} and Theorem~\ref{th:feasibleboot} give
\begin{equation}\label{eq:contrast-covariance-bound}
 \sup_{b,b'\in\mathcal B}
 |\Ghat_T^{\mathcal R}(b,b')-\Gamma_{\mathcal R}(b,b')|
 \le C_{\mathcal R}^2
       \sup_{a,a'\in\cA}|\Ghat_T^f(a,a')-\Gamma(a,a')|
 \pto0.
\end{equation}
By Appendix~\ref{app:dmr} and Assumption~\ref{as:restriction}, $\Gamma_{\mathcal R}$ is continuous with diagonal bounded above and away from zero.
Since $\varepsilon_T\to0$, \eqref{eq:contrast-covariance-bound} implies that the floor in \eqref{eq:contraststudentizer} is inactive throughout $\mathcal B$ with probability approaching one and that
\begin{equation}\label{eq:scale-consistency}
 \|\widehat\sigma_{\mathcal R,T}-\sigma_{\mathcal R}\|_\infty\pto0,
 \qquad
 \|\widehat\sigma_{\mathcal R,T}^{-1}-\sigma_{\mathcal R}^{-1}\|_\infty\pto0.
\end{equation}

With the population scale, the sampling and conditional bootstrap limits follow from Theorems~\ref{th:fclt} and~\ref{th:feasibleboot} under the bounded linear map $z\mapsto\mathcal Rz/\sigma_{\mathcal R}$ from $\cC$ into $C(\mathcal B)$.
The sampling numerator is tight and the bootstrap numerator is conditionally tight in probability.
By \eqref{eq:scale-consistency}, their products with $\widehat\sigma_{\mathcal R,T}^{-1}-\sigma_{\mathcal R}^{-1}$ are therefore negligible, so
\begin{equation}\label{eq:studentized-convergence}
 X_{\mathcal R,T}\Rightarrow X_{\mathcal R},
 \qquad
 \dBL\{\cL^*(X_{\mathcal R,T}^*),\cL(X_{\mathcal R})\}\pto0,
\end{equation}
on $C(\mathcal B)$.

Set $M_{\mathcal R}=\|X_{\mathcal R}\|_\infty$ and let $F_{\mathcal R}$ be its distribution function.
The centered Gaussian process $X_{\mathcal R}$ has unit marginal variances and continuous paths on compact $\mathcal B$, hence is separable and almost surely bounded.
Thus \citet[Corollary~2.1]{chernozhukov2014anti} gives $\E M_{\mathcal R}<\infty$ and
\begin{equation}\label{eq:inference-anticoncentration}
 \sup_{x\in\R}\Prb\{|M_{\mathcal R}-x|\le\epsilon\}
 \le4\epsilon\{\E M_{\mathcal R}+1\},\qquad\epsilon>0.
\end{equation}
Hence $F_{\mathcal R}$ is continuous.
Applying the supremum norm in \eqref{eq:studentized-convergence} and then \citet[Lemma~2.5]{bucher2019} yields
\begin{equation}\label{eq:supremum-cdf}
 \|X_{\mathcal R,T}\|_\infty\Rightarrow M_{\mathcal R},
 \qquad
 \sup_{x\in\R}|\widehat F_{\mathcal R,T}(x)-F_{\mathcal R}(x)|\pto0,
\end{equation}
where $\widehat F_{\mathcal R,T}(x)=\Prb^*\{S_T^{\mathcal R,*}\le x\}$.
These centered limits hold also under fixed alternatives satisfying the same conditions.

\subsection{Proof of Corollary~\ref{th:simultaneous}}\label{app:simultaneous}

Simultaneous coverage in \eqref{eq:bandcoverage} occurs exactly when $\|X_{\mathcal R,T}\|_\infty\le\widehat c^{\mathcal R}_{T,1-\tau}$.
Under $H_0^{\mathcal R}$, $S_T^{\mathcal R}=\|X_{\mathcal R,T}\|_\infty$, so rejection is the complementary event.
Equation~\eqref{eq:supremum-cdf} and \citet[Lemma~4.2 and Corollary~4.3]{bucher2019} therefore give limiting coverage $1-\tau$ at each fixed law satisfying the assumptions.
Under the null they also give asymptotic size $\tau$ and an asymptotically uniform strict-tail $p$-value.
By continuity of $F_{\mathcal R}$, replacing $>$ by $\ge$ in the bootstrap tail as in \eqref{eq:bootstrap-pvalue} changes this $p$-value by at most
\begin{equation}\label{eq:bootstrap-jumps}
 \sup_x\{\widehat F_{\mathcal R,T}(x)-\widehat F_{\mathcal R,T}(x-)\}
 \le2\sup_x|\widehat F_{\mathcal R,T}(x)-F_{\mathcal R}(x)|
 =\op(1).
\end{equation}
This proves \eqref{eq:testsize} without requiring unique quantiles.

The maximum half-width is $\Op(T^{-1/2})$ since \eqref{eq:supremum-cdf} and \eqref{eq:scale-consistency} give $\widehat c^{\mathcal R}_{T,1-\tau}=\Op(1)$ and $\|\widehat\sigma_{\mathcal R,T}\|_\infty=\Op(1)$.
Since $(\mathcal R\widehat Z_T^*)(b)$ is conditionally Gaussian with variance $\Ghat_T^{\mathcal R}(b,b)$, its rescaled conditional quantile spread as in \citet{chernozhukov2013} equals $\widehat\sigma_{\mathcal R,T}(b)$ wherever the floor is inactive.

For fixed bounded $\mathcal R\theta-\rho$, the supremum in \eqref{eq:contrasttest} depends continuously on the centered error and the positive scale in the uniform norm on $C(\mathcal B)$.
It is thus finite and measurable even for discontinuous departures.
At a fixed alternative, choose $b_0$ with $d_0:=|(\mathcal R\theta)(b_0)-\rho(b_0)|>0$.
By \eqref{eq:scale-consistency} and \eqref{eq:supremum-cdf},
\[
 S_T^{\mathcal R}\ge
 \frac{\sqrt T\,d_0}{\widehat\sigma_{\mathcal R,T}(b_0)}
 -\|X_{\mathcal R,T}\|_\infty\pto\infty.
\]
Since $\widehat c^{\mathcal R}_{T,1-\tau}=\Op(1)$, the rejection probability tends to one.
Equations~\eqref{eq:supremum-cdf}--\eqref{eq:bootstrap-jumps} give $p_T^{\mathcal R}=1-F_{\mathcal R}(S_T^{\mathcal R})+\op(1)\pto0$.\hfill$\square$

\subsection{Proof of Corollary~\ref{th:estimated-restrictions}}\label{app:kinkproof}

\paragraph{Augmented oracle class and linearization.}
On the same windows $W_t$, augment $\{\psi_{h,\delta}\}$ by the centered, jointly measurable component $\{u_\delta:\delta\in\Delta\}$, where $u_\delta(X)=f_\delta(X)-\zeta(\delta)$.
For $R_\Delta=\sup_{\delta\in\Delta}|\delta|$ and $D=\operatorname{diam}(\Delta)$,
\[
 |u_\delta|\le2R_\Delta,\qquad
 |u_\delta-u_{\delta'}|\le2|\delta-\delta'|
 \le2D^{1-\kappa_0}|\delta-\delta'|^{\kappa_0}.
\]
Thus the augmented class satisfies Assumption~\ref{as:oracle} with the same $(s_0,q_0,\kappa_0)$ and enlarged constants.
With the same mixing bound \eqref{eq:windowmix} and $H+2$ components in \eqref{eq:brackets}, the proof in Appendix~\ref{app:dmr} gives a joint functional Gaussian limit.
In particular, \eqref{eq:lrbound} ensures continuity of the surface--moment covariances.
The identity $\sqrt T(\widehat\zeta-\zeta)=T^{-1/2}\sum_tu(X_t)$ and \eqref{eq:ual} give joint uniform asymptotic linearity and hence the same limit for $\sqrt T(\thhat-\theta,\widehat\zeta-\zeta)$.

\paragraph{Oracle and feasible bootstrap.}
Use common multipliers for the surface and moments.
All lag products, including surface--moment products, have uniformly bounded $L^{q_0/2}$ norms and the same primitive window length $j+p+H+1$.
With $q_0>4$, \eqref{eq:lagvariance}--\eqref{eq:covrate} apply, and the increment bound for $u_\delta$ gives \eqref{eq:bootmoments}.
The proof of Lemma~\ref{lem:oracleboot} then gives uniform covariance consistency and joint conditional convergence for the augmented oracle process.

Centering at $\widehat\zeta$ adds $-(\widehat\zeta-\zeta)S_T^*$ to the oracle multiplier process for the moments, with $S_T^*$ as in \eqref{eq:center}.
Since $\E^*[(S_T^*)^2]\le\ell_T$,
\[
 \E^*\| (\widehat\zeta-\zeta)S_T^*\|_\infty^2
 \le\ell_T\|\widehat\zeta-\zeta\|_\infty^2
 =\Op(\ell_T/T)=\op(1).
\]
Together with \eqref{eq:replacementmain}, this proves joint conditional convergence of the feasible multiplier process under either alternative in Assumption~\ref{as:product}.
By the displayed bound and \eqref{eq:gaussiantail}, the conditional variances of the replacement errors are uniformly $\op(1)$.
With oracle variances uniformly $\Op(1)$, conditional Cauchy--Schwarz as in Appendix~\ref{app:replacement} gives uniform feasible covariance consistency, including both mixed terms.

\paragraph{Restriction map and studentization.}
The $L^1$ shift condition gives $\theta\in\cC$, and $\det M_\zeta=2a\E[(a-|X|)_+]>0$.
By continuity of evaluation and smoothness of matrix inversion, \eqref{eq:kink-contrast} defines a continuously Fr\'echet differentiable map $\mathcal K$ of $(\theta,\zeta)$ into $C(\mathcal B)$.
Moment estimation affects both $q_\delta=(\delta,\zeta(\delta))$ and the benchmark matrix $M_\zeta$.
Differentiating $M_\zeta v_h=\Theta_h$ gives $dv_h=M_\zeta^{-1}(d\Theta_h-dM_\zeta\,v_h)$, hence
\[
 d(q_\delta v_h)=w(\delta)\,d\Theta_h+
 c_h\{d\zeta(\delta)-w_+(\delta)\,d\zeta(a)-w_-(\delta)\,d\zeta(-a)\}.
\]
Subtracting this differential from $d\theta_h(\delta)$ and applying the derivative to $(\psi_t,u_t)$ gives \eqref{eq:kink-score}.
Linearity in $\theta$ and smooth inversion on a neighborhood with determinant bounded away from zero give
\[
 \|\mathcal K(\theta+z,\zeta+v)-\mathcal K(\theta,\zeta)
       -D\mathcal K_{(\theta,\zeta)}[z,v]\|_\infty
 \le C\{\|v\|_\infty^2+\|v\|_\infty\|z\|_\infty\}.
\]
The joint root-$T$ rates make the remainder $\op(T^{-1/2})$, so uniformly on $\mathcal B$,
\[
 \sqrt T(\widehat C-C)=T^{-1/2}\sum_t\chi_t+\op(1).
\]
Joint uniform consistency implies that $M_{\widehat\zeta}$ is invertible with probability approaching one and the fitted derivative converges in operator norm.
Conditional tightness permits its substitution in the bootstrap, so the sampling and conditional bootstrap limits both equal $D\mathcal K_{(\theta,\zeta)}$ applied to the joint Gaussian limit.
The estimators of $w$ and $c_h$ converge uniformly to bounded limits, so the finite sums in \eqref{eq:kink-score} preserve uniform consistency of the Bartlett estimator \eqref{eq:contrastcovhat}.
Under the adjusted variance lower bound, the studentization and calibration arguments of Appendices~\ref{app:studentization}--\ref{app:simultaneous} now apply, including under fixed alternatives.

\paragraph{Evaluation at a sample scale.}
Let $A$ be a compact neighborhood of $s>0$ such that $\pm a,ad\in\Delta$ for $a\in A$ and normalized shifts $d\in\mathcal D$, a fixed compact set separated from $0,\pm1$.
If the determinant and adjusted variance are positive at $s$, continuity bounds them away from zero on a sufficiently small $A$.
The map $(\theta,\zeta)\mapsto\{C_h^a(ad)\}_{a,h,d}$ into $C(A\times\cH_{\mathrm I}\times\mathcal D)$ has a uniformly bounded, continuous derivative in $(\theta,\zeta)$.
The functional delta method \citep{vandervaart1996} therefore gives the Gaussian limit of the centered process on this enlarged domain.

Let $s_X\pto s$ and evaluate both estimator and target at the realized scale $a=s_X$.
For testing, impose the kink null at every $a\in A$.
For a band under alternatives, the target is $C_h^{s_X}(s_Xd)$.
The expansion holds uniformly in $a$, so stochastic equicontinuity gives the same limiting law for the centered process at $s_X$ as at $s$.
Conditional stochastic equicontinuity of the adjusted multiplier process and uniform covariance consistency on the enlarged domain give the corresponding bootstrap and scale approximations at $s_X$.
\hfill$\square$

\subsection{Proof of Corollary~\ref{th:inference-grid}}\label{app:inference-grid}

For the kink restriction, use the adjusted studentized processes of Appendix~\ref{app:kinkproof} in place of those in \eqref{eq:studentized-process}.
For $x\in C(\mathcal B)$, write $g_T(x)=\max_{b\in\mathcal B_T}|x(b)|$ and let $\omega(x,d)=\sup_{d_{\mathcal B}(b,b')\le d}|x(b)-x(b')|$.
If $x_T\to x$ uniformly, then
\begin{equation}\label{eq:grid-mapping}
 |g_T(x_T)-\|x\|_\infty|
 \le\|x_T-x\|_\infty+\omega(x,d_T)\longrightarrow0.
\end{equation}
Thus $g_T(X_{\mathcal R,T})\Rightarrow M_{\mathcal R}$ by the extended continuous mapping theorem \citep[Theorem~1.11.1]{vandervaart1996}.
For the bootstrap, $g_T$ is 1-Lipschitz, so
\begin{align*}
 &\dBL\{\cL^*(g_T(X_{\mathcal R,T}^*)),\cL(M_{\mathcal R})\}\\
 &\quad\le
 \dBL\{\cL^*(X_{\mathcal R,T}^*),\cL(X_{\mathcal R})\}
 +\dBL\{\cL(g_T(X_{\mathcal R})),\cL(M_{\mathcal R})\}
 \pto0.
\end{align*}
The first term vanishes by \eqref{eq:studentized-convergence} and the second by the almost sure convergence $g_T(X_{\mathcal R})\to M_{\mathcal R}$ in \eqref{eq:grid-mapping}.

Let $\widetilde F_{\mathcal R,T}$ be the empirical distribution function of the $N_T$ conditionally independent bootstrap grid maxima.
Since $F_{\mathcal R}$ is continuous, the equivalence of assertions~(c) and~(f) in \citet[Lemma~2.3]{bucher2019} gives
\begin{equation}\label{eq:simulation-cdf}
 \sup_x|\widetilde F_{\mathcal R,T}(x)-F_{\mathcal R}(x)|\pto0
\end{equation}
whenever $N_T\to\infty$.
Both the full centered supremum and, under the null, the observed grid maximum converge in law to $M_{\mathcal R}$.
With the empirical grid critical value, the calibration argument of Appendix~\ref{app:simultaneous} therefore gives coverage throughout $\mathcal B$ and asymptotic size $\tau$.
By \eqref{eq:bootstrap-jumps} applied to $\widetilde F_{\mathcal R,T}$, counting ties leaves the $\operatorname{Unif}[0,1]$ limit of the empirical $p$-value unchanged.

For consistency, let $d=\mathcal R\theta-\rho$ (or $d=C$ for the kink test) be continuous with $d(b_0)\ne0$.
Choose $b_T\in\mathcal B_T$ with $d_{\mathcal B}(b_T,b_0)\le d_T$, so $d(b_T)\to d(b_0)$.
Uniform scale consistency and tightness of the centered process imply divergence of the grid statistic at these points.
Under this fixed alternative, \eqref{eq:simulation-cdf} still gives a tight empirical critical value and an empirical $p$-value tending to zero in probability.
No relative rates are required beyond $d_T\to0$ and $N_T\to\infty$.\hfill$\square$

\clearpage
\section{Primitive Conditions for Series First Stages}\label{app:series}

This appendix provides primitive conditions under which a common tensor-product series estimator for the conditional mean and the Riesz adjustment satisfies the first-stage requirements of Assumptions~\ref{as:versions}, \ref{as:nuis} and~\ref{as:product}(a).
The construction accommodates unbounded density ratios and conditional residual moments and allows the two first stages to converge at different rates.

Appendix~\ref{app:series-estimator} introduces the primitive conditions and describes the estimator.
Appendix~\ref{app:series-bounds} verifies the requisite score bounds using the sufficient conditions in Appendix~\ref{app:primitive}.
Appendix~\ref{app:series-sign} applies the results to the sign model and examines the finite-sample performance of the estimator.

\begin{proposition}[Series first stages]\label{prop:series}
Maintain the dependence, observation windows and neighbors-left-out folds of Section~\ref{sec:setup}.
Let $d$ be the dimension of $U=(X,Z)$ and $m_{\mathrm{s}}\ge2$ an integer smoothness order.
Set $\vartheta=m_{\mathrm{s}}/(2m_{\mathrm{s}}+d)$.
Under either set of primitive conditions below, the series estimator defined in Appendix~\ref{app:series-estimator} satisfies Assumptions~\ref{as:versions}, \ref{as:nuis} and~\ref{as:product}(a) with $s=2$, $q=15/7$ and $\kappa=1$.
The following upper bounds hold on the admissible training sets, uniformly over folds, up to deterministic $T^{o(1)}$ factors.
\[
\begin{array}{lccc}
\hline
\text{Regressor tails}&\max_h\norm{d_h}_2&\sup_\delta\norm{b_\delta}_2&
 \sup_{h,\delta}|P(b_\delta d_h)|\\[2pt]
\hline
\text{Sub-Gaussian (SG)}&T^{-\vartheta}&T^{-\vartheta}&T^{-2\vartheta}\\
\text{Finite moments (FM)}&T^{-\vartheta(1-2/\nu)}&T^{-\vartheta}&T^{-2\vartheta(1-1/\nu)}\\
\hline
\end{array}
\]
Here $d_h=\widehat g_h-g_{0,h}$ and $b_\delta=\widehat\alpha_\delta-\alpha_{0,\delta}$.
\end{proposition}

In (SG), $m_{\mathrm{s}}>d/2$ makes both errors $o(T^{-1/4})$.
In (FM), the regression may converge more slowly.
The stronger smoothness restriction still makes the product bias $o(T^{-1/2})$.

\subsection{Primitive conditions and series estimator}\label{app:series-estimator}

Write $|u|=\norm{u}_\infty$.
Suppose $X\mid Z=z$ has density $f(x\mid z)>0$ everywhere.
No density for $Z$ is required.
Assume $g_{0,h}$ and $r_\delta(x,z)=f(x-\delta\mid z)/f(x\mid z)$ are continuous in $u$ and $C^{m_{\mathrm{s}}}$ within each orthant, with derivatives extending to its boundary from within.
This allows kinks at zero.
Assume also that $r_\delta$ is $C^2$ in $\delta$.

Let $B_g(u)$ and $B_r(u)$ bound the absolute values of the respective functions and their partial derivatives in $u$ through total order $m_{\mathrm{s}}$, with $B_r$ also bounding the first two shift derivatives.
The bounds are uniform over $h$ and $|\delta|\le1+\max_{t\in\Delta}|t|$.
Put $W_q(u)=\max_h w_{h,q}(u)$ as in~\eqref{eq:weightedB}.
Fix $\nu\ge9$ and assume one of the following conditions for constants $C,c>0$.
\begin{itemize}[leftmargin=3.5em,itemsep=2pt,parsep=0pt]
\item[\textbf{(SG)}] $P(|U|>t)\le C e^{-ct^2}$ for $t\ge0$,
$B_g+B_r+W_q\le Ce^{C|u|}$ and $2m_{\mathrm{s}}>d$.
\item[\textbf{(FM)}] $P|U|^\nu<\infty$, $\nu\ge2(m_{\mathrm{s}}+1)$,
$B_g\le C(1+|u|)$, $B_r+W_q\le C$ and $2m_{\mathrm{s}}(1-2/\nu)>d$.
\end{itemize}

\paragraph{Series estimator.}
Write $U^\delta=(X+\delta,Z)$ and $D_\delta v=v(U^\delta)-v(U)$.
Let $P_n$ average over the $n\asymp T$ training dates in a fold.
For the $N$-dimensional basis $\mathbf p$ below, I form $Q_n=P_n[\mathbf p\mathbf p^\top]+\varpi_T I_N$ once per fold for both raw fits,
\[
 \widetilde g_h(u)=\mathbf p(u)^\top Q_n^{-1}P_n[\mathbf p Y_h],\qquad
 \widetilde\alpha_\delta(u)=\mathbf p(u)^\top Q_n^{-1}P_n[D_\delta\mathbf p].
\]
The second uses $P D_\delta v=P(\alpha_{0,\delta}v)$ with $\alpha_{0,\delta}=r_\delta-1$.

\paragraph{Basis.}
Truncate each coordinate to $[-R_T,R_T]$, apply $\varphi(x)=\operatorname{sgn}(x)\log(1+|x|)$ and divide each side of zero into equal cells of width $w_T$, allowing integer rounding.
Take
\[
 R_T\asymp T^{2\vartheta/\nu},\qquad
 w_T\asymp T^{-1/(2m_{\mathrm{s}}+d)},\qquad
 \varpi_T\asymp (\log T)^4/T .
\]
Use tensor polynomials of degree at most $m_{\mathrm{s}}-1$ per coordinate with the Lagrange basis on $m_{\mathrm{s}}$ equally spaced nodes per interval, including both endpoints.
Sharing face nodes ensures continuity.

\paragraph{Clipping and interpolation.}
For $M_T=\exp\{(\log T)^{3/4}\}$, clip $\widetilde g_h(u)$ at $\pm M_T(1+|u|)$ and evaluate it at the actual shifted argument.
Fit $\widetilde\alpha_\delta$ on a deterministic grid in $\Delta$ with gaps of order $T^{-\vartheta/2}$, including endpoints and zero if applicable.
Clip at $\pm M_T$ before interpolating linearly in $\delta$.
Tuning constants are fixed and positive.

\subsection{Verification of the score bounds}\label{app:series-bounds}

The proof of Proposition~\ref{prop:series} proceeds in three steps.
Lemma~\ref{lem:series-approx} establishes approximation bounds for both nuisance functions.
Lemma~\ref{lem:series-estimation} controls the stability of the empirical Gram matrix and derives the corresponding estimation rates.
Lemma~\ref{lem:series-slope} bounds the slope of the fitted regression needed to control the regularity of the score errors in the size of the shock.
Together, these results allow us to verify the sufficient conditions in Appendix~\ref{app:primitive}.

In (SG) I use the central region $|u|\le L_T=(\log T)^{2/3}$ throughout.
There $B_g+B_r+W_q\le T^{o(1)}$, and the tail bound gives
\[
 P[T^C e^{C|U|}\mathbf 1\{|U|>L_T-a\}]=o(T^{-A})
 \qquad\text{for all fixed } A,C>0,\ a\ge0.
\]

\begin{lemma}[Approximation]\label{lem:series-approx}
For $f_0=g_{0,h}$ or $\alpha_{0,\delta}$ there is a deterministic $v^*=\mathbf p^\top c^*$ satisfying, uniformly in $h,\delta$,
\[
 \norm{v^*-f_0}_2+\sqrt{\varpi_T}\,\norm{c^*}_2
 \le T^{-\vartheta+o(1)}
 \begin{cases}
 R_T &\text{for the regression under (FM)},\\
 1 &\text{otherwise}.
 \end{cases}
\]
For the adjustment, $\norm{v^*}_\infty\le T^{o(1)}$.
\end{lemma}

\begin{proof}
Interpolate $f_0$ at the nodes, clipping nodal values to $\pm M_T$ in (SG).
Each cell lies in one orthant, and interpolation on the unit cube is bounded in sup norm and reproduces Taylor polynomials of order $m_{\mathrm{s}}-1$.
Rescaling thus bounds the error on unclipped cells by $Cw_T^{m_{\mathrm{s}}}$ times the largest transformed derivative of order $m_{\mathrm{s}}$.
The derivatives of $\varphi^{-1}$ have magnitude $1+|u_i|$, varying by at most a factor $e^{w_T}$ per cell.

In (SG), cells meeting the central region eventually lie in $|u|\le L_T+1$, where clipping is inactive and transformed derivatives are $T^{o(1)}$.
The tail contributes negligibly since $\norm{v^*}_\infty\le CM_T$.
In (FM), the chain rule bounds the regression and adjustment errors inside the box by $Cw_T^{m_{\mathrm{s}}}(1+|u|)^{m_{\mathrm{s}}+1}$ and $Cw_T^{m_{\mathrm{s}}}(1+|u|)^{m_{\mathrm{s}}}$, respectively, both $O(w_T^{m_{\mathrm{s}}})$ in $L^2$ since $\nu\ge2(m_{\mathrm{s}}+1)$.
Outside, the interpolants obey the same growth bounds as the truths, giving $L^2$ errors $O(R_T^{1-\nu/2})$ and $O(R_T^{-\nu/2})$ by the $\nu$th moment bound.

Now $w_T^{m_{\mathrm{s}}}\asymp R_T^{-\nu/2}\asymp T^{-\vartheta}$ and $N\asymp(w_T^{-1}\log T)^d$ gives $\sqrt{N\varpi_T}=T^{-\vartheta+o(1)}$.
Only the regression in (FM) needs nodal values of order $R_T$.
The bounded local basis gives the sup bound for the adjustment.
\end{proof}

\begin{lemma}[Stability and estimation]\label{lem:series-estimation}
Put $Q=P[\mathbf p\mathbf p^\top]+\varpi_T I_N$ and $\norm{c}_Q^2=c^\top Qc$.
With probability tending to one, simultaneously over folds,
\[
 \tfrac12 Q\preceq Q_n\preceq 2Q,\qquad
 \norm{\widehat c-c^*}_Q\le T^{-\vartheta+o(1)}
 \begin{cases}
 R_T &\text{regression in (FM)},\\
 1 &\text{otherwise},
 \end{cases}
\]
where $\widehat c$ is the raw coefficient vector and $c^*$ is from Lemma~\ref{lem:series-approx}.
The bounds are uniform over horizons and shift nodes.
The $L^2$ rates of Proposition~\ref{prop:series} hold after clipping and interpolation.
\end{lemma}

\begin{proof}
Group the ordered training dates by position modulo $B=\lceil C_0\log T\rceil$.
Each group has $n_b\asymp T/\log T$ dates at least $B$ apart, so its law differs from the product law in total variation by at most $(n_b-1)\beta_W(B)$.
By geometric mixing these errors sum to $o(1)$ for large $C_0$.
Under each product law apply Bernstein's inequality with parameter $C_1\log T$ and take a union bound over polynomially many deterministic bounded functions $V$ of a window.
For large $C_1$, transfer the joint event once per group and average to obtain, with probability tending to one,
\[
 |(P_n-P)V|\le C\left(\sqrt{PV^2}\,\frac{\log T}{\sqrt T}
                 +\norm{V}_\infty\frac{(\log T)^2}{T}\right).
\]

\emph{Local Gram matrices.} Assign each transformed, clamped observation to one cell $E$, breaking ties deterministically.
Let $p_E$ collect the $m_{\mathrm{s}}^d$ local basis functions times the cell indicator.
Set $Q_E=P[p_Ep_E^\top]+\varpi_T I$ and $\mathbf z_E=Q_E^{-1/2}p_E$.
Since $P\mathbf z_{E,i}^2\le1$ and the bounded reference basis gives $\norm{\mathbf z_E}_2\le C/\sqrt{\varpi_T}$, we have $P[\mathbf z_{E,i}^2\mathbf z_{E,j}^2]\le C/\varpi_T$.
By the sampling bound, each entry of $(P_n-P)[\mathbf z_E\mathbf z_E^\top]$ and hence its operator norm in fixed dimension are uniformly of order
\[
 O\!\left(\frac{\log T}{\sqrt{T\varpi_T}}+
           \frac{(\log T)^2}{T\varpi_T}\right)=o(1).
\]
For local coefficients $c_E$ the quadratic form error is thus $o(1)c_E^\top Q_Ec_E$.
Each observation enters one cell and each node belongs to at most $2^d$ cells, so
\[
 \sum_{E} c_{E}^\top Q_{E}c_{E}
 =P[(\mathbf p^\top c)^2]+\varpi_T\sum_{E}\norm{c_{E}}_2^2
 \le 2^d\norm{c}_Q^2.
\]
Hence $|c^\top(Q_n-Q)c|\le o(1)\norm{c}_Q^2$ for every $c$.
Cell probabilities need no lower bound and cells may be empty.

\emph{Normal equations.} Write $S=\mathbf p Y_h$ or $D_\delta\mathbf p$ and $\mathbf z=Q^{-1/2}\mathbf p$.
Since $PS=P[\mathbf p f_0]$ in either case,
\[
 Q_n(\widehat c-c^*)=(P_n-P)(S-\mathbf p v^*)+P[\mathbf p(f_0-v^*)]-\varpi_T c^*.
\]
Premultiplying by $Q^{-1/2}$ and using the matrix bound gives
\[
 \norm{\widehat c-c^*}_Q\le2\left(
 \norm{(P_n-P)Q^{-1/2}(S-\mathbf p v^*)}_2+
 \norm{f_0-v^*}_2+\sqrt{\varpi_T}\,\norm{c^*}_2\right).
\]
The last two terms use Cauchy--Schwarz with $P[\mathbf z\mathbf z^\top]\preceq I_N$ and $Q\succeq\varpi_T I_N$, respectively, and are controlled by Lemma~\ref{lem:series-approx}.

\emph{Regression.} Conditioning on $U$ in $Y_h-v^*=e_h+f_0-v^*$ gives
\[
 P\norm{\mathbf z(Y_h-v^*)}_2^2\le T^{o(1)}N+
 C\varpi_T^{-1}\norm{f_0-v^*}_2^2 .
\]
Here I use $P\norm{\mathbf z}_2^2\le N$ and the bound on $W_q$ for the residual, and $\norm{\mathbf z}_2^2\le C/\varpi_T$ for the (SG) tail and approximation error.
Under each product law the centered group mean satisfies the same second moment bound divided by $n_b$.
Markov's inequality with a $(\log T)^2$ multiplier costs $O((\log T)^{-2})$ per group.
The group comparison then gives the rate since $\sqrt{N/n_b}=T^{-\vartheta+o(1)}$ and $n_b\varpi_T\to\infty$.

\emph{Adjustment.} Each coordinate of $D_\delta\mathbf z-\mathbf z v^*$ has envelope $T^{o(1)}\varpi_T^{-1/2}$ and second moment $T^{o(1)}$ by Lemma~\ref{lem:series-approx} and $P\mathbf z_i(U^\delta)^2=P[r_\delta\mathbf z_i^2]$, splitting at $L_T$ in (SG).
The sampling bound gives $T^{-1/2+o(1)}$ per coordinate uniformly over the shift nodes, hence $T^{-\vartheta+o(1)}$ for the vector norm.

The $L^2$ rates at the nodes follow from $\norm{\mathbf p^\top c}_2\le\norm{c}_Q$ and Lemma~\ref{lem:series-approx}.
Clipping contracts distances and affects the truths only in the negligible (SG) tail for large $T$.
Linear interpolation takes convex combinations of endpoint errors.
The squared mesh width bounds the additional $L^2$ error from interpolating the true adjustment by $CT^{-\vartheta}\sup_\delta\norm{\partial_\delta^2 r_\delta}_2$.
All events are measurable and the folds are fixed in number.
\end{proof}

\begin{lemma}[Weighted slope bound]\label{lem:series-slope}
For every $v=\mathbf p^\top c$,
\[
 \sup_{\delta\in\Delta}\norm{\partial_x v(U^\delta)}_2
 \le T^{o(1)}w_T^{-1}\norm{c}_Q,\qquad
 \norm{\partial_x v}_\infty\le C w_T^{-1}\varpi_T^{-1/2}\norm{c}_Q .
\]
\end{lemma}

\begin{proof}
The sup bound follows from the reference basis derivatives, $|\varphi'|\le1$ and $\norm{c}_2\le\varpi_T^{-1/2}\norm{c}_Q$.
Fix $z$ and a mesh interval $I$ in $x$.
Rescaling the fixed-degree polynomial in $t=\varphi(x)$ to the unit interval gives $\int |\partial_t v|^2\,dt\le Cw_T^{-2}\int |v|^2\,dt$.
The inequality carries over to $x$ since the squared slope and level acquire factors $(1+|x|)^{-1}$ and $1+|x|$, respectively.

In (FM) every such $I$ has width $O((1+R_T)w_T)=o(1)$ since $\nu>2m_{\mathrm{s}}$.
In (SG) restrict to $|z|\le L_T$ and intervals meeting $|x|\le L_T$, of width $O((1+L_T)w_T)=o(1)$.
For $x,y\in I$ the extra unit in the shift range thus gives $f(x-\delta\mid z)/f(y\mid z)=r_{\delta+y-x}(y,z)\le T^{o(1)}$ uniformly in $\delta$.
Consequently
\[
 \int_I |\partial_x v(x,z)|^2 f(x-\delta\mid z)\,dx
 \le T^{o(1)}w_T^{-2}\int_I |v(x,z)|^2 f(x\mid z)\,dx .
\]
Sum over $I$ and integrate over $Z$, using $\norm{v}_2\le\norm{c}_Q$ and $\partial_x v=0$ for $|x|>R_T$.
In (SG) the sup bound and the tail estimate with $a=\max_{\delta\in\Delta}|\delta|$ make the omitted contribution negligible.
\end{proof}

\begin{proof}[Proof of Proposition~\ref{prop:series}]
For Assumption~\ref{as:versions}, the ridge penalty gives a unique fit for every training input.
Shared nodes, clipping and interpolation give finite, jointly measurable evaluations and continuous paths on a common full-measure set.
I take the events in Lemma~\ref{lem:series-estimation} as admissible sets and apply Appendix~\ref{app:primitive} with fits fixed, uniformly over folds, horizons and shifts.

\emph{Score radii in~\eqref{eq:radii}.} Put $\vartheta_g=\vartheta$ in (SG) and $\vartheta_g=\vartheta(1-2/\nu)$ in (FM).
Interpolating the $L^2$ rates of Lemma~\ref{lem:series-estimation} gives
\[
 \norm{d_h}_q\le T^{-\vartheta_g+\vartheta/15+o(1)},\qquad
 \norm{b_\delta}_q\le T^{-14\vartheta/15+o(1)}.
\]
In (SG) use $2/q=14/15$ with the sup bounds on the central region and the tail estimate elsewhere.
In (FM) use $\norm{b_\delta}_\infty\le M_T+C$ and $\norm{d_h}_\nu=O(M_T)$, with weight $(1/q-1/\nu)/(1/2-1/\nu)$ on the regression $L^2$ rate.
The weights $r_\delta$, $W_q$ and $|b_\delta|$ are at most $T^{o(1)}$ on that region in (SG) and everywhere in (FM).
Thus~\eqref{eq:weightedA}--\eqref{eq:weightedB} and $C_{h,\delta}=b_\delta d_h$ give the first rate for all three radii and imply integrability.

\emph{Shift regularity in~\eqref{eq:moduli}--\eqref{eq:rates}.} The paths in Appendix~\ref{app:primitive} are absolutely continuous on compact intervals.
Clipping and grid spacing give $\widehat\alpha_\delta$ a pointwise Lipschitz bound of $O(M_T T^{\vartheta/2})$, so $B_r$ and~\eqref{eq:derB}--\eqref{eq:derC} give moduli $T^{\vartheta/2+o(1)}$ for $B,C$.

For $A$, Lemmas~\ref{lem:series-approx}--\ref{lem:series-estimation} imply $\norm{\widehat c}_Q=O(1)$ for the raw regression.
Interpolating the bounds in Lemma~\ref{lem:series-slope} gives
\[
 \norm{r_\delta^{1/q}\partial_x\widetilde g_h}_q
 =\norm{\partial_x\widetilde g_h(U^\delta)}_q
 \le T^{o(1)}w_T^{-1}\varpi_T^{-(1-2/q)/2}
 \le T^{\vartheta/2+1/30+o(1)} .
\]
Here $w_T^{-1}\asymp T^{\vartheta/m_{\mathrm{s}}}$ and $m_{\mathrm{s}}\ge2$.
Clipping adds at most $M_T$ to the slope.
The envelopes bound the contributions of the true regression slope and $(\partial_\delta r_\delta)d_h$ in~\eqref{eq:derA} by $T^{o(1)}$.

For $s=2$ and $\kappa=1$, take $r_{j,T}=T^{-\vartheta_g+\vartheta/15+o(1)}$ and $L_{j,T}=T^{\vartheta/2+1/30+o(1)}$ for $j\in\{A,B,C\}$.
These satisfy~\eqref{eq:lipschitz} since $\nu\ge9$, $\vartheta>1/4$ and
\[
 \vartheta_g-\vartheta/15-\vartheta/2-1/30\ge (13/30-2/9)\vartheta-1/30>0 .
\]

\emph{Product bias in~\eqref{eq:bias}.} By Cauchy--Schwarz and Lemma~\ref{lem:series-estimation},
\[
 \sup_{h,\delta}|P(b_\delta d_h)|\le
 \sup_\delta\norm{b_\delta}_2\max_h\norm{d_h}_2
 \le T^{-\vartheta_g-\vartheta+o(1)} .
\]
In each case the dimension restriction is precisely $\vartheta_g+\vartheta>1/2$, as required by Assumption~\ref{as:product}(a).
\end{proof}

\paragraph{Oracle scores.}
Assumption~\ref{as:oracle} follows with $(s_0,q_0,\kappa_0)=(2,q,1)$.
The level and shift Lipschitz constant of $D_\delta g_{0,h}+\alpha_{0,\delta}e_h$ are bounded by $Ce^{C|U|}(1+|e_h|)$ in (SG) and $C(1+|U|+|e_h|)$ in (FM).
These bounds belong to $L^q$ by conditioning, and centering preserves them up to constants.
If $W_6$ satisfies the bound on $W_q$, we may take $q_0=6$.

\subsection{Application to the sign model}\label{app:series-sign}

\begin{appcorollary}\label{cor:series-sign}
For the stationary model~\eqref{eq:simulation-dgp} and each fixed $\lambda\in[0,4]$, Proposition~\ref{prop:series} applies with $d=3$, $m_{\mathrm{s}}=3$ and $\nu=9$.
Use piecewise quadratic polynomials in each transformed coordinate.
The following upper bounds omit deterministic $T^{o(1)}$ factors.
\[
\begin{array}{lccc}
\hline
\text{Innovations}&\max_h\norm{d_h}_2&\sup_\delta\norm{b_\delta}_2&
                      \sup_{h,\delta}|P(b_\delta d_h)|\\[2pt]
\hline
\text{Gaussian}& T^{-1/3}&T^{-1/3}&T^{-2/3}\\
\sqrt{0.8}\,t_{10}&T^{-7/27}&T^{-1/3}&T^{-16/27}\\
\hline
\end{array}
\]
\end{appcorollary}

\begin{proof}
For $s=(x,y)$ set $c(x)=0.5x-0.4\lambda x_+$, $b(s)=(0.3x+0.3y,0.3x+0.5y-0.3\lambda x_+)$ and $J(v)=(v_1,c(v_1)+v_2)$.
For fixed innovations the map $S_{t-1}\mapsto S_t=J(b(S_{t-1})+\varepsilon_t)$ has piecewise Jacobians
\[
 \begin{pmatrix}0.3&0.3\\0.3u+v&0.5+0.3u\end{pmatrix},
 \qquad (u,v)\in[-1.1,0.5]\times[-0.9,0.3].
\]
Under $\norm{s}_*^2=x^2+0.45y^2$ the four corner norms are below $0.894$, so convexity of the operator norm and continuity across pieces give a global contraction factor of $0.9$.

Backward iteration gives a stationary solution bounded in norm by $C\sum_{j\ge0}0.9^j|\varepsilon_{t-j}|$, hence sub-Gaussian tails or a finite ninth moment by Jensen's inequality.
The innovation density has integrable gradient and $J$ cannot increase total variation, so the transition kernel is Lipschitz in total variation.
Coupling independent stationary starts with common shocks for $j-1$ steps and comparing their final transitions gives $\beta_S(j)\le C(0.9)^{j-1}$ by the Markov property.

For $z=S_{t-1}$ and $u=x-b_1(z)$ the ratios are $e^{\delta u-\delta^2/2}$ and $[(8+u^2)/(8+(u-\delta)^2)]^{11/2}$.
The first meets (SG) since $u$ is linear.
For bounded shifts the Student fraction tends uniformly to one in both tails, stays bounded away from zero and has bounded derivatives through order three, giving (FM).

For the joint innovation density $k$ and $F_0(s)=y$, define
\[
 H_j(t)=\int F_j(J(v))k(v-t)\,dv,\qquad F_{j+1}(s)=H_j(b(s)).
\]
For $\norm{i}_1\le3$ both laws satisfy $\int(1+|v|)|\partial^i k(v)|\,dv<\infty$.
Thus if $F_j$ grows at most linearly, differentiating $k(v-t)$ gives $|\partial^i H_j(t)|\le C_j(1+|t|)$.
Induction through the piecewise affine $b$ gives the one-sided derivative bounds for $F_h$.
By dominated convergence within each orthant they pass to $g_{0,h}(x,z)=\E F_h(x,c(x)+b_2(z)+\varepsilon_{2t})$, with possible kinks only at $x=0$ and $z_1=0$.

Setting $\varepsilon_{2t}$ and future shocks to zero changes $Y_{t+h}$ by at most $C_H$ times the sum of their magnitudes.
Independence from $U_t$ and conditional centering thus give bounded $W_6$.
Since $9\ge2(3+1)$ and $6(1-2/9)>3$, the primitive conditions hold, and $q_0=6$ gives Theorem~\ref{th:feasibleboot} under~\eqref{eq:bandwidth}.
\end{proof}

\begin{appcorollary}[Studentization in the sign model]\label{cor:series-studentization}
Under Corollary~\ref{cor:series-sign}, for each fixed $\lambda\in[0,4]$ and either innovation law, the long-run variances for the response bands and the proportionality, sign-symmetry and additive-kink tests are bounded away from zero on the respective compact domains of Sections~\ref{sec:shape-tests} and~\ref{sec:estimated-restrictions}.
Thus Corollaries~\ref{th:simultaneous}--\ref{th:inference-grid} apply to the series estimator of Proposition~\ref{prop:series} under~\eqref{eq:bandwidth} and the stated benchmark, domain and numerical approximation conditions.
\end{appcorollary}

\begin{proof}
\begin{samepage}
Fix $(h,\delta)$ in the relevant domain and let $f$ be the density of $\varepsilon_{1t}=x_t-b_1(S_{t-1})$.
With $U_t=(x_t,S_{t-1})$, \eqref{eq:score} and~\eqref{eq:psi} give each centered score the form
\[
 \chi_t=D(U_t)+A(\varepsilon_{1t})y_{t+h},\qquad
 A(u)=\sum_{j=1}^J a_j\left\{\frac{f(u-\delta_j)}{f(u)}-1\right\}.
\]
\end{samepage}
To the response pair $(\delta,1)$, \eqref{eq:linearity-contrast} adds $(\delta_0,-\delta/\delta_0)$, \eqref{eq:symmetry-contrast} adds $(-\delta,1)$ and~\eqref{eq:kink-score} adds $(a,-w_+(\delta))$ and $(-a,-w_-(\delta))$.
The moment correction enters $D$.

If $A$ were constant, $\sum_j a_j f(u-\delta_j)=c_0 f(u)$ for some $c_0$.
Fourier transformation gives $\sum_j a_j e^{i\omega\delta_j}=c_0$ near zero, where the characteristic function is nonzero.
Derivatives of orders $1,\ldots,J$ at zero give a homogeneous Vandermonde system in the $a_j\delta_j$.
The shifts are distinct and nonzero, so all $a_j$ vanish, contradicting the unit coefficient on $\delta$.

To rule out cancellation across dates, put $V_T=\sum_{s=1}^T\chi_s$ and select anchors
\[
 \mathcal I_T=\{h+2+k(2h+3): k=0,1,\ldots\}\cap[1,T-h-1],
 \qquad |\mathcal I_T|=T/(2h+3)+O(1).
\]
Let $\mathcal G$ be the sigma-field generated by all states outside the blocks $B_t=[t-1,t+h]$, $t\in\mathcal I_T$.
By the Markov factorization and the positive transition density in~\eqref{eq:simulation-dgp}, the blocks are conditionally independent, each with full support.
Each $\chi_s$ depends only on states in $[s-1,s+h]$, which meets at most one selected block.
Hence
\[
 \Var(V_T\mid\mathcal G)
 =\sum_{t\in\mathcal I_T}\Var
 \left(\left.\sum_{s=t-h-1}^{t+h+1}\chi_s\,\right|\,\mathcal G\right).
\]
Within each inner sum, only $\chi_t$ involves both $S_{t-1}$ and $y_{t+h}$.
Increasing $y_{t+h}$ by one with all other coordinates fixed, including $x_t$ when $h=0$, changes the sum by $A(\varepsilon_{1t})$ plus a term that does not depend on $S_{t-1}$.
Varying $S_{t-1}$ moves $\varepsilon_{1t}$ over the real line.
Thus the sum is nonconstant and, by continuity and full support, has positive conditional variance.

Each inner sum uses states from $t-h-2$ through $t+2h+1$, and the conditional block law depends only on $S_{t-2}$ and $S_{t+h+1}$.
By stationarity the conditional variances have a common positive expectation $v$ independent of $T$.
By total variance and absolute covariance summability,
\[
 \sum_{\ell\in\Z}\Cov(\chi_0,\chi_\ell)
 =\lim_{T\to\infty}T^{-1}\Var(V_T)
 \ge\frac{v}{2h+3}>0 .
\]
Indeed,~\eqref{eq:oracle} with $q_0=6$, continuous weights and the bounded Lipschitz moment terms in~\eqref{eq:kink-score} give a uniform $L^6$ bound and $L^2$ continuity in the shift.
By~\eqref{eq:covineq} and geometric mixing the covariance series converges absolutely and uniformly.
Its sum is therefore continuous, so compactness and finitely many horizons give the uniform lower bounds.
Finally, Lipschitz continuity of $c$ and contraction under common innovations give the $L^1$ bound in Corollary~\ref{th:estimated-restrictions} with $\gamma=1$.
\end{proof}

\begingroup
\setlength{\intextsep}{4pt plus 2pt minus 2pt}
\setlength{\abovecaptionskip}{2pt}
\renewcommand{\arraystretch}{0.94}
\enlargethispage{8pt}
\paragraph{Monte Carlo evidence.}
I repeat the experiment in Table~\ref{tab:nlo-simulation} with the series fits of Proposition~\ref{prop:series} and fresh simulation and bootstrap draws.
In a separate pilot, I used regressor quantiles, first-stage errors and coverage to choose $R_T=5T^{2/27}$ and the common penalty $\varpi_T=3\times10^{-5}(\tfrac18+\tfrac78\cdot\tfrac{250}{T})(\log T)^4/T$ for sample size $T$.
Rounding $\log(1+R_T)/(5T^{-1/9})$ gives one cell per side and $125$ nodes at each $T$.
I interpolate the clipped adjustment over $\lceil 6T^{1/6}\rceil$ equal intervals on each half of $[-1.5,1.5]$.

\begin{table}[!htb]
\centering\small\singlespacing
\caption{Simultaneous coverage and rejection frequencies with series fits (percent)}
\label{tab:series-simulation}
\begin{tabular}{rr@{\hspace{2em}}rrr@{\hspace{2em}}rrr}
\hline\hline
& & \multicolumn{3}{c}{Standardized $t_{10}$ innovations} & \multicolumn{3}{c}{Gaussian innovations} \\
\cline{3-5}\cline{6-8}
$\lambda$ & $T$ & Coverage & Prop. & Sym. & Coverage & Prop. & Sym. \\
\hline
0 & 250 & 94.0 & 5.5 & 5.7 & 93.3 & 8.1 & 7.6 \\
 & 500 & 95.6 & 5.5 & 4.9 & 93.9 & 7.1 & 6.9 \\
 & 1000 & 95.4 & 5.8 & 4.6 & 94.6 & 8.1 & 5.3 \\
 & 2000 & 95.9 & 4.6 & 4.3 & 95.6 & 6.5 & 4.9 \\
\noalign{\smallskip}
0.5 & 250 & 94.1 & 8.7 & 7.9 & 92.4 & 10.0 & 8.3 \\
 & 500 & 95.1 & 9.9 & 8.9 & 94.9 & 12.4 & 11.0 \\
 & 1000 & 95.5 & 15.9 & 16.1 & 95.0 & 20.0 & 16.0 \\
 & 2000 & 96.0 & 30.8 & 32.2 & 94.5 & 31.7 & 30.6 \\
\noalign{\smallskip}
1 & 250 & 94.9 & 10.7 & 12.1 & 94.5 & 13.3 & 11.4 \\
 & 500 & 95.0 & 22.3 & 21.9 & 93.1 & 23.1 & 22.3 \\
 & 1000 & 95.2 & 50.1 & 49.2 & 94.5 & 49.5 & 47.1 \\
 & 2000 & 95.6 & 91.2 & 90.7 & 93.6 & 87.7 & 85.9 \\
\noalign{\smallskip}
2 & 250 & 95.1 & 25.1 & 25.1 & 94.9 & 24.1 & 25.8 \\
 & 500 & 94.6 & 65.1 & 63.7 & 92.8 & 62.1 & 62.6 \\
 & 1000 & 95.1 & 98.6 & 98.2 & 93.4 & 96.8 & 97.6 \\
 & 2000 & 95.8 & 100.0 & 100.0 & 93.1 & 100.0 & 100.0 \\
\noalign{\smallskip}
3 & 250 & 95.9 & 39.6 & 40.2 & 94.4 & 37.9 & 40.4 \\
 & 500 & 94.8 & 90.4 & 88.6 & 93.8 & 86.7 & 86.3 \\
 & 1000 & 95.4 & 100.0 & 99.9 & 93.5 & 100.0 & 99.9 \\
 & 2000 & 95.1 & 100.0 & 100.0 & 93.8 & 100.0 & 100.0 \\
\noalign{\smallskip}
4 & 250 & 95.7 & 50.0 & 53.0 & 93.3 & 46.6 & 51.4 \\
 & 500 & 95.7 & 95.9 & 95.6 & 94.3 & 95.8 & 95.5 \\
 & 1000 & 95.2 & 99.9 & 99.8 & 93.7 & 100.0 & 100.0 \\
 & 2000 & 95.5 & 100.0 & 100.0 & 93.3 & 100.0 & 100.0 \\
\hline\hline
\end{tabular}
\par\medskip
\begin{minipage}{0.96\linewidth}\footnotesize
Each cell uses 1,000 replications. Monte Carlo standard errors are at most 1.6 percentage points.
Coverage is simultaneous over all shock sizes and horizons. Prop. and Sym. give rejection frequencies for proportionality and sign symmetry. Both nulls hold at $\lambda=0$.
\end{minipage}
\end{table}

\endgroup

\clearpage
\bibliography{source}
\bibliographystyle{apalike}

\end{document}